\documentclass[manuscript,screen,review,natbib=true]{acmart}
\AtBeginDocument{%
  }

\setcopyright{acmlicensed}
\copyrightyear{2026}
\acmYear{2026}
\acmDOI{XXXXXXX.XXXXXXX}
\acmConference[Conference acronym 'XX]{Make sure to enter the correct
  conference title from your rights confirmation email}{June 03--05,
  2018}{Woodstock, NY}
\acmISBN{978-1-4503-XXXX-X/2018/06}

\usepackage{booktabs} 
\usepackage{multirow} 
\usepackage{graphicx} 
\usepackage{algorithm}
\usepackage{algpseudocode}
\usepackage{makecell}
\usepackage[table]{xcolor}
\usepackage{soul}
\usepackage{hhline}
\usepackage[normalem]{ulem}

\useunder{\uline}{\ul}{}
\newcommand{\rotatecell}[2]{%
  \rotatebox[origin=c]{90}{\makecell[c]{#1\\#2}}%
}

\algnewcommand\algorithmicforeach{\textbf{for each}}
\algdef{S}[FOR]{ForEach}[1]{\algorithmicforeach\ #1\ \algorithmicdo}

\begin{document}

\title{CoRePo: Co-optimized Refinement Poisoning Attacks on Sequential Recommenders}


\author{Tao Jin}
\email{221123120193@zjut.edu.cn}
\orcid{0009-0002-6831-5351}
\affiliation{%
  \institution{Zhejiang University of Technology}
  \country{China}
}

\author{Guohao Wang}
\email{hakan.gs1117@gmail.com}
\orcid{0009-0003-8892-0150}
\affiliation{%
  \institution{Zhejiang University of Technology}
  \country{China}
}

\author{Zhengwei Gu}
\email{211125030138@zjut.edu.cn}
\orcid{0009-0007-8885-1289}
\affiliation{%
  \institution{Zhejiang University of Technology}
  \country{China}
}

\author{Zeyu Wang}
\email{vencent\_wang@outlook.com}
\orcid{0000-0001-7863-1070}
\affiliation{%
  \institution{Zhejiang University of Technology}
  \country{China}
}

\author{Songtao Peng}
\email{Pengst.AIing@gmail.com}
\orcid{0000-0003-2906-6081}
\affiliation{%
  \institution{Zhejiang University of Technology}
  \country{China}
}

\author{Shanqing Yu}
\email{shanqingyu@zjut.edu.cn}
\orcid{0000-0001-5170-8082}
\affiliation{%
  \institution{Zhejiang University of Technology}
  \country{China}
}

\author{Qi Xuan}
\email{xuanqi@zjut.edu.cn}
\orcid{0000-0002-1042-470X}
\affiliation{%
  \institution{Zhejiang University of Technology}
  \country{China}
}

\author{Xin Zheng}
\email{xin.zheng2@rmit.edu.au}
\orcid{0000-0003-0915-7787}
\affiliation{%
  \institution{RMIT University}
  \country{Australia}
  }
  
\makeatletter
\authorsaddresses{%
  \@mkauthorsaddresses
  \\
  \noindent
  Corresponding authors: Songtao Peng and Xin Zheng.
}
\makeatother

\renewcommand{\shortauthors}{Jin et al.}

\begin{abstract}

Poisoning attacks threaten sequential recommender systems by injecting malicious user profiles into training data to promote target items. Existing autoregressive methods train surrogate generators and construct poisoning sequences using target-oriented next-item predictions.  However, their attack-oriented design introduces two limitations: (1) during generator training, overly restrictive formulations of target-oriented objectives may distort the generator's learned preference structure, leading to unrealistic poisoning sequences; (2) during sequence generation, repeatedly selecting similar high-scoring items leads to homogeneous poisoning profiles. Together, these limitations reduce profile realism and diversity, thereby compromising both attack stealthiness and effectiveness.
To address these challenges, we propose \textbf{Co}-optimized \textbf{Re}finement \textbf{Poison}ing (\textbf{CoRePo}), consisting of two components: Preference-Constrained Target Generation Optimization jointly trains the generator with the recommendation objective and a relaxed band-constrained attack objective that supports plausible next-item selection while limiting disruption to learned preferences. Controlled Candidate Refinement combines inter-sequence frequency penalization, representation-distance reranking, and target-aware validity filtering to reduce profile homogenization and promote target items across broader user preference groups. Experiments on three real-world datasets show that, with only 10\% of user interaction sequences observable, CoRePo achieves a 48.81\% average relative improvement in target-item HR@10 over the strongest baseline, with only a marginal impact on recommendation performance for genuine users.
\end{abstract}




\maketitle

\section{Introduction}
Sequential recommender systems (SRSs) have become an important paradigm in modern online platforms \cite{zhou2018deep,van2013deep,lian2014geomf,Yu2026Dafmr}, providing personalized recommendations by modeling users' evolving preferences from their historical interaction sequences. By capturing sequential dependencies and item-transition patterns, SRSs have achieved strong performance across various recommendation scenarios. However, their data-driven nature also makes them vulnerable to adversarial manipulation, raising increasing concerns about the security and reliability of sequential recommendation. Adversaries can conduct poisoning attacks by injecting fake user profiles with carefully constructed interaction sequences into the training data of SRSs. These malicious sequences can alter the learned user-preference representations and item-transition patterns, leading the recommender to favor specific target items. Existing studies have shown that even a small amount of poisoned data can significantly affect recommendation rankings \cite{lam2004shilling,li2016data,he2018adversarial,Wang2025DataFree}. Given the potential impact of such attacks, it is important to investigate poisoning attacks against SRSs. Such research can help reveal their security vulnerabilities and provide information for developing more robust defense mechanisms.

\begin{figure}[!t]
    \centering
    \includegraphics[width=1\linewidth]{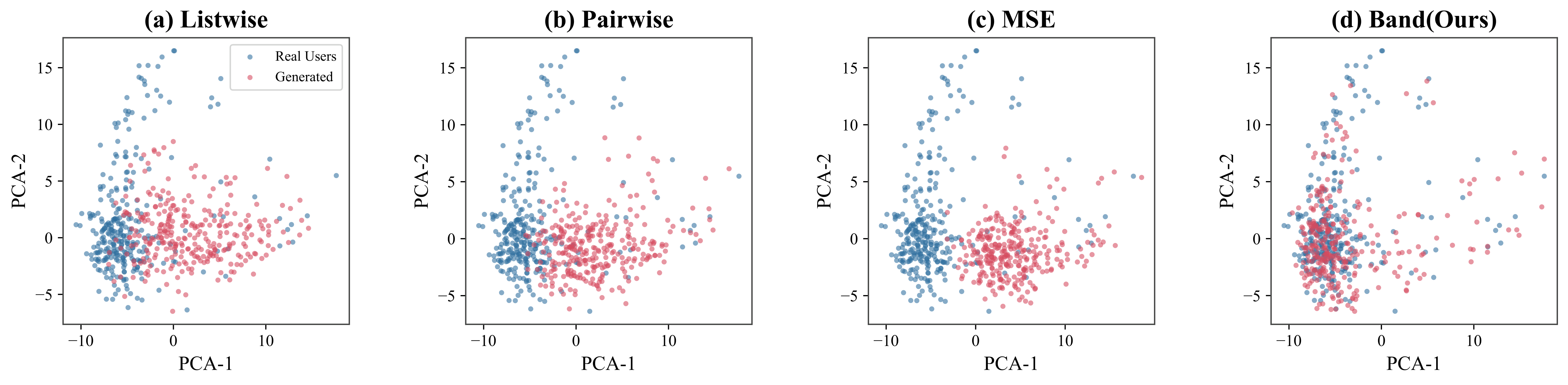}
    \caption{Latent-space distributions of real users and generated poisoning profiles. The generators are trained using different target-oriented objectives, while all poisoning profiles are generated under the same autoregressive setting. (a)--(d) show the PCA projections of profiles generated by the generators trained with Listwise, Pairwise, MSE, and our Band objective, respectively.}
    \label{fig:atk_loss_preference_impact_paper}
    \Description{PCA visualizations and metric comparisons showing how different attack objectives affect generated user distributions and preference preservation.}
\end{figure}

\begin{figure}[!t]
    \centering
    \includegraphics[width=1\linewidth]{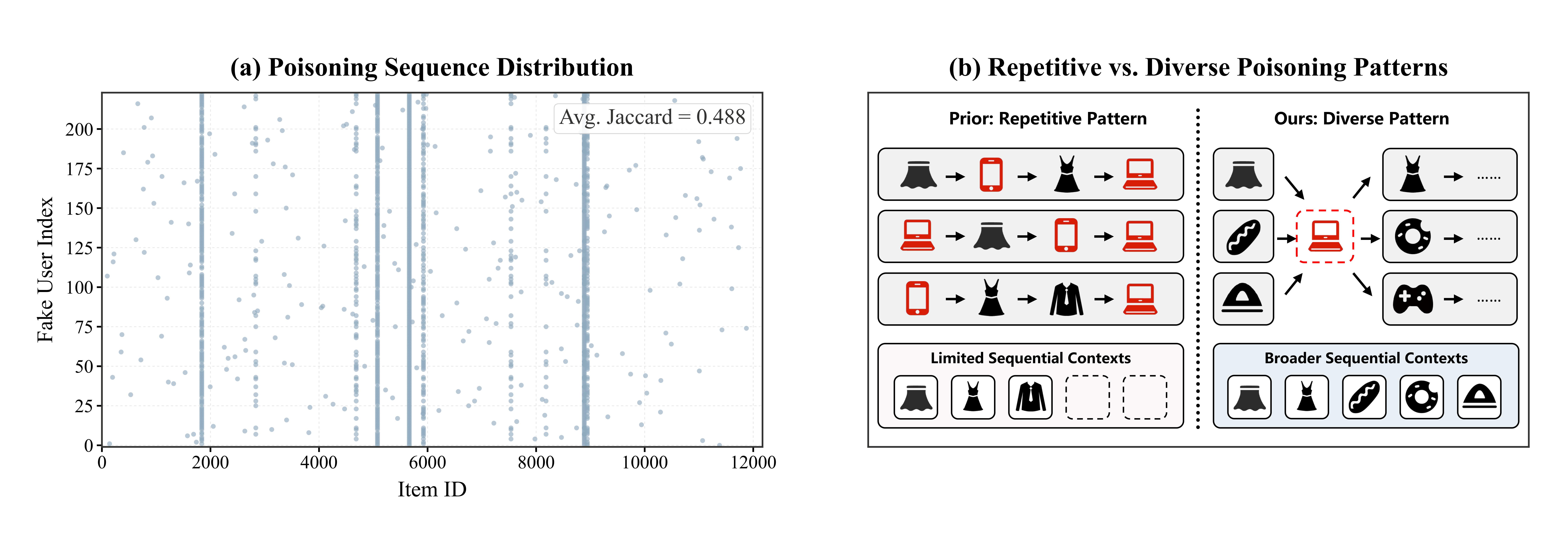}
    \caption{Effect of poisoning sequence diversity on attack performance.
    (a) Distribution of item interactions across generated poisoning profiles, with item IDs on the x-axis and fake-user indices on the y-axis. The average Jaccard similarity is annotated in the plot.
    (b) Schematic comparison of repetitive and diverse poisoning patterns, showing their item transitions and corresponding sequential contexts.
   } 
    \label{fig:poisoning_sequence_distribution_and_patterns}
\end{figure}

In recommender system poisoning, existing attacks can be roughly grouped into heuristic-based and optimization-based methods. Heuristic attacks rely on hand-crafted rules, such as pairing the target item with popular items \cite{lam2004shilling,burke2005segment,mobasher2007attacks}. However, their effectiveness on SRSs is often limited because fixed rules fail to capture user-specific preferences and sequential item-transition patterns.
Meanwhile, optimization-based attacks generate poisoning sequences by optimizing their influence on recommendation outcomes. In collaborative filtering, this process is commonly formulated as bilevel optimization with a surrogate model \cite{wang2023revisiting,zhao2025harnessing,zhang2021DataPoisoning,Wu2024Accelerat}. However, directly extending this paradigm to SRSs is challenging because user behaviors are modeled as separate interaction sequences, lacking the explicit user–item coupling exploited in collaborative filtering and making the influence of poisoned profiles on genuine users more indirect. To bypass this limitation, some sequential poisoning studies \cite{zhang2020practical,song2020poisonrec} resort to reinforcement learning to search for effective poisoning policies. However, such methods typically rely on unrealistic data-access assumptions and suffer from the large action space of sequential item selection. More recent studies \cite{yue2021black,zhao2025diversity} instead adopt surrogate-based generation. They first train a surrogate model on accessible interactions as the generator, with target-oriented objectives encouraging the target item to appear in generated sequences and form target-related transition patterns, and then use it to autoregressively construct poisoning profiles.
Although surrogate-based autoregressive poisoning methods have made progress in attacking SRSs, their attack stealthiness and effectiveness remain limited, which can be mainly attributed to two challenges:

\begin{itemize}

\item \textbf{Training-stage generator preference distortion.}
We examine poisoning profiles generated by surrogate models trained with representative target-oriented objectives and find that they clearly deviate from genuine users in the latent space, as shown in Fig.~\ref{fig:atk_loss_preference_impact_paper}(a)--(c). This is mainly because existing objectives impose strong target-oriented constraints that disturb the preference structure learned by the generator, producing less realistic poisoning profiles.

\item \textbf{Generation-stage profile homogenization.}
We further examine diversity across poisoning profiles and observe substantial item overlap, with a high average Jaccard similarity, as shown in Fig.~\ref{fig:poisoning_sequence_distribution_and_patterns}(a). Since next-item selection tends to favor high-scoring candidates, different fake users may select overlapping items and form similar transition patterns. As a result, poisoning profiles repeatedly reinforce similar target–context associations, limiting the exposure of the target item to diverse preference contexts and thus reducing the contextual coverage of the attack. As shown in Fig.~\ref{fig:poisoning_sequence_distribution_and_patterns}(b), increasing inter-sequence diversity expands contextual coverage and improves attack effectiveness.
\end{itemize}

Based on these observations, we propose \textbf{Co}-optimized \textbf{Re}finement \textbf{Poison}ing (\textbf{CoRePo}), a targeted poisoning framework for SRSs. To obtain a more suitable generator for poisoning-profile generation, CoRePo introduces a \emph{Preference-Constrained Target Generation Optimization} (PCTGO) module that jointly optimizes the generator with the recommendation objective and a band-constrained attack objective. Rather than imposing strong target-oriented constraints, the proposed objective softly regulates the target score within a reasonable high-ranking region, maintaining a more natural candidate-score distribution while reducing disturbance to the learned preference structure. To improve the diversity of generated poisoning profiles, CoRePo further employs a \emph{Controlled Candidate Refinement} (CCR) module. CCR applies inter-sequence frequency penalization to discourage repeated item selection across fake profiles, and representation-distance reranking to encourage diverse transitions within each sequence. It further filters generated sequences according to the target item's occurrence position. Together, these operations reduce profile homogenization, enrich target-related contextual patterns, and improve both attack coverage and profile stealthiness. In summary, our main contributions are as follows:
\begin{itemize}
\item We propose a \emph{Preference-Constrained Target Generation Optimization} module for surrogate-generator training. It introduces a band-constrained attack loss that regulates the target score within a reasonable high-ranking region, avoiding excessive target dominance while reducing disturbance to the learned preference structure.

\item We design a \emph{Controlled Candidate Refinement} module for autoregressive sequence generation. It improves inter-sequence diversity through frequency penalization and intra-sequence diversity through representation-distance reranking, reducing repetitive patterns and broadening target-related contexts.

\item Experiments on three real-world datasets and two representative SRS models show that, when only 10\% of user interactions are observable, \textbf{CoRePo} achieves an average relative improvement of 48.81\% in target item HR@10 over the best-performing baseline, while causing only marginal changes in normal recommendation performance.

\end{itemize}

\section{Related Work}
In this section, we review the related work from two perspectives: sequential recommender systems and poisoning attacks against recommender systems.
\subsection{Sequential Recommender Systems}

SRSs aim to model users’ evolving interests from historical interaction sequences and exploit temporal dependencies among items for next-item prediction or Top-K recommendation. Unlike traditional collaborative filtering methods that mainly capture static user preferences, SRSs emphasize the contextual effects of recent behaviors and the joint modeling of short-term and long-term interests. Therefore, they have been widely adopted in high-frequency interaction scenarios such as e-commerce, content platforms, and news feeds.

Early SRS methods were mainly based on Markov assumptions and factorization techniques. For example, FPMC \cite{rendle2010factorizing} combines personalized preference modeling with Markov transition modeling for next-item recommendation. With the development of deep learning, neural sequence encoders have been introduced to capture more complex behavioral dependencies. Representative methods include RNN-based models such as GRU4Rec \cite{hidasi2015session}, and CNN-based models such as Caser \cite{tang2018personalized} and NextItNet \cite{yuan2019simple}, which improve sequential representation learning by modeling local patterns and longer-range dependencies.

Recently, self-attention and transformer-based architectures \cite{vaswani2017attention} have become the dominant paradigm in SRSs. SASRec \cite{kang2018self} introduces self-attention into sequential recommendation to adaptively capture dependencies among historical items, while BERT4Rec \cite{sun2019bert4rec} adopts a bidirectional transformer with a Cloze-style prediction objective to exploit bidirectional contextual information. TiSASRec \cite{li2020time} further incorporates temporal-interval information into the attention mechanism, enabling more time-aware sequential modeling. Beyond backbone architectures, graph neural networks and self-supervised learning have also been explored to enhance sequence modeling. SR-GNN \cite{wu2019session} represents session sequences as graphs to capture high-order transition relations, while S3-Rec \cite{zhou2020s3} and CL4SRec \cite{xie2022contrastive} leverage self-supervised or contrastive objectives to alleviate sparsity and improve representation robustness.

Overall, existing SRS studies have substantially improved the modeling of dynamic user preferences and sequential dependencies. However, these advantages also make SRSs highly dependent on user interaction sequences. Since model training and recommendation generation are directly driven by historical behavior data, maliciously injected fake sequences can manipulate the learned transition patterns and preference representations, making SRSs vulnerable to poisoning attacks.

\subsection{Poisoning Attacks against Recommender Systems}
Recommender systems are inherently vulnerable to data poisoning attacks because they are trained on open user interactions. By injecting fake profiles or malicious interaction logs, attackers can bias learned representations and ranking decisions to promote target items or suppress competitors. Early poisoning attacks mainly rely on heuristic rules, such as combining the target item with randomly selected fillers to mimic normal user diversity \cite{lam2004shilling}, or pairing the target item with popular items to exploit co-occurrence effects \cite{o2005recommender}. Although these heuristic attack methods are simple and intuitive, their attack effectiveness is usually limited because they ignore temporal dependencies and contextual preferences in the user interaction sequence.
With the development of learning-based optimization, adversarial data and structural perturbations have increasingly been formulated as optimization problems~\cite{yu2025finegrained}, while recommender-system poisoning typically generates or updates fake profiles according to learnable objectives and surrogate models. Tang et al.~\cite{tang2020revisiting} revisit adversarially learned injection attacks and show that optimizing fake user behaviors on a surrogate recommender can significantly improve target promotion. Wang et al.~\cite{wang2023revisiting} further introduce ranking-oriented objectives to directly optimize the target item’s position in recommendation lists. Zhao et al.~\cite{zhao2025harnessing} exploit heterogeneous social relations to enhance the exposure of cold-start items. These studies demonstrate the effectiveness of optimization-based attacks in conventional recommendation settings. However, directly applying these methods to SRSs remains challenging because user behaviors are modeled as separate ordered interaction sequences, rather than through the explicit user--item coupling commonly exploited in collaborative filtering. Consequently, poisoned and genuine sequences have no direct input-level connections, weakening the gradient-based influence of injected profiles on predictions for genuine users. In SRSs, such influence must instead be established indirectly by altering the sequential transition patterns and preference representations learned by the model. Therefore, effective poisoning requires not only injecting influential items, but also organizing them into plausible sequential contexts that can induce target-related transition patterns while remaining consistent with realistic user behavior.

Motivated by these challenges, recent studies have turned to reinforcement learning and generative strategies for poisoning attacks against SRSs. On the reinforcement-learning side, LOKI~\cite{zhang2020practical} trains a DQN-based poisoning policy on a local ensemble recommender simulator and transfers the generated sequential profiles to the black-box victim, using influence functions to estimate attack outcomes without repeatedly retraining the simulator. PoisonRec~\cite{song2020poisonrec} instead models fake-user behavior generation as a model-free MDP, learns from observable target item exposure rewards, and employs a biased complete binary tree to improve exploration over the large discrete item space. Although these methods demonstrate the feasibility of adaptive sequential poisoning, they often require frequent interaction with the target or simulator, rely on relatively strong knowledge assumptions, and may suffer from unstable policy learning or mode collapse, resulting in repetitive and less natural injected behaviors. Wang et al. \cite{wang2023poisoning} extend the attack scope to self-supervised sequential recommenders by generating fake sequences with GAN-based models \cite{goodfellow2020generative} and enforcing the inclusion of the target item, but the generated sequences may still lack sufficient control over preference preservation and cross-sequence diversity.

Beyond reinforcement learning, surrogate-based and autoregressive generation have become important directions for sequential poisoning attacks. Yue et al. \cite{yue2021black} repeatedly query the victim model to distill a surrogate model, and then organize attacks based on the learned surrogate. More recently, DDSP \cite{zhao2025diversity} characterizes the conflict between target promotion and recommendation relevance at the objective level, and proposes a dual-promotion objective combined with diversity-aware autoregressive generation and beam search to reduce target repetition and improve stealthiness.

Overall, existing sequential poisoning attacks have made steady progress, but several limitations remain insufficiently addressed. First, some existing methods rely on relatively strong access assumptions, such as full knowledge of the training data or frequent interactions with the victim model, which limits their practicality in real-world scenarios. Second, reinforcement-learning-based methods often suffer from unstable training and poor convergence due to the large discrete action space of sequential item selection. They may also fall into mode collapse, repeatedly generating similar poisoning trajectories instead of exploring diverse attack patterns. Third, existing methods largely overlook inter-sequence diversity across fake users. As a result, the generated poisoning sequences tend to cover only a narrow range of user preference contexts, making the attack effective mainly for users with similar interests while limiting its impact on broader user groups.

\section{Problem Statement}
\subsection{Attack Background}

A poisoning attack can be characterized by three essential factors: the attack goal, the attack capability, and the attack knowledge.

\noindent\textbf{Attack goal.}
Poisoning attacks against recommendation systems can generally be categorized into promotion attacks, demotion attacks, and availability attacks. Promotion attacks aim to increase the exposure of a target item, demotion attacks seek to reduce the visibility of competing items, and availability attacks attempt to degrade the overall recommendation quality. This work focuses on the most common and practically motivated promotion attack. Given a target item $i_t$, the attacker injects a small number of fabricated user interactions so that $i_t$ appears in the Top-K recommendation lists of as many genuine users as possible, achieving higher hit rates and more favorable ranking positions. Meanwhile, the attack should avoid noticeable global performance degradation or abnormal interaction patterns to maintain stealthiness.

\noindent\textbf{Attack capability.}
In principle, any data-driven recommender can be significantly affected if the attacker is allowed to inject a sufficiently large number of fake users and interactions. Therefore, the robustness of a recommender system should be evaluated together with the attacker’s poisoning budget. To reflect realistic resource and stealth constraints, we adopt a limited-budget setting, where the attacker can only inject a small amount of fabricated data. Specifically, we set the number of injected fake users to 1\% of the number of genuine users, i.e., $|\mathcal{U}_f|=0.01|\mathcal{U}|$, and assign each fake user a sequence length consistent with the experimental protocol. This setting follows a commonly used low-budget protocol in prior poisoning studies \cite{fang2018poisoning,zhang2020practical,song2020poisonrec,wang2023poisoning,zhao2025diversity} and allows us to evaluate attack effectiveness under low-cost and stealth-constrained manipulation.

\noindent\textbf{Attack knowledge.}
We consider a partial-knowledge, limited-query black-box setting. The attacker has no access to the victim model parameters, gradients, or full training data, but knows that the target system adopts a sequential recommendation mechanism, which can often be inferred from its interaction interface and next-item recommendation outputs. The attacker can observe the complete interaction sequences of 10\% of randomly sampled users and uses them to train a surrogate model. In addition, a limited number of black-box recommendation outputs are available for validation and model-specific hyperparameter selection, without exposing any internal states of the victim model. Such partial observations may be obtained from publicly accessible reviews, ratings, or user activity traces on platforms such as Amazon, Yelp, and social media \cite{hasan2025based,singh2019analysis}. Under this setting, we evaluate the effectiveness and stealthiness of the proposed attack.

\subsection{Poisoning Setting and Attack Goal}
\label{subsec:poison-setting-goal}
We consider a sequential recommender model trained on an interaction dataset
\(\mathcal{D}\), with item set \(\mathcal{I}\) and normal user set
\(\mathcal{U}\). For each user \(u\in\mathcal{U}\), the interaction
history is a time-ordered sequence
\(\mathbf{s}_u=[i_{u,1},\ldots,i_{u,T_u}]\), where
\(T_u=|\mathbf{s}_u|\) and \(i_{u,k}\in\mathcal{I}\).
At the \(k\)-th prediction step, the model observes the prefix
\(\mathbf{s}_u^{(<k)}=[i_{u,1},\ldots,i_{u,k-1}]\) and outputs
\begin{equation}
\hat{y}_{u,i}^{(k)}=[f_\theta(\mathbf{s}_u^{(<k)})]_i
\end{equation}
where \(\hat{y}_{u,i}^{(k)}\) denotes the predicted score of item
\(i\in\mathcal{I}\) as the next interaction.
The model is trained by minimizing a standard recommendation loss $\mathcal{L}_{\text{rec}}$:
\begin{equation}
\theta^{*}=\arg\min_{\theta}\ \mathcal{L}_{\text{rec}}(\theta;\mathcal{S}),
\label{eq:clean-train}
\end{equation}
where $\mathcal{S}=\{\mathbf{s}_u \mid u\in\mathcal{U}\}$ denotes the set of normal-user sequences. At inference time, the system returns a Top-K list for user $u$ according to $\hat{y}_u$.

In the poisoning setting, an attacker injects fake users $\mathcal{U}_f$ with fabricated sequences
$\mathcal{S}_f=\{\mathbf{s}_u\mid u\in\mathcal{U}_f\}$, forming $\tilde{\mathcal{S}}=\mathcal{S}\cup\mathcal{S}_f$. The goal is to promote a target item $i_t\in\mathcal{I}$ in genuine users' Top-K lists while keeping overall utility largely intact.

Let $f_{\theta_v^*}$ be the deployed victim. Conceptually, the attack can be written as:
\begin{equation}
\begin{aligned}
\max\quad 
&
\sum_{u\in\mathcal{U}}
\mathbb{I}
\left(
\operatorname{rank}({f_{\theta_v^*}}(i_t|u))
\le K
\right)
\\[2mm]
\text{s.t.}\quad
&
\theta_v^{*}
=
\arg\min_{\theta_v}
\mathcal{L}_{\mathrm{rec}}
\left(\theta_v;\mathcal{S}\cup\mathcal{S}_f\right),
\\
&
|\mathcal{S}_f|\leq B .
\end{aligned}
\label{eq:bilevel-opt-victim}
\end{equation}

Since \(f_{\theta_v^*}\) is inaccessible, we collect an observable subset of data \(\mathcal{S}'\) from a subset of observable users \(\mathcal{U}' \subset \mathcal{U}\), train a white-box surrogate \(f_w\) on \(\mathcal{S}'\), and use it as a generator. Moreover, because the injected sequences consist of discrete item selections and the victim-model training process is inaccessible, $\mathcal{L}_{\text{atk}}$ cannot be directly backpropagated to $\mathcal{S}_f$. We therefore optimize the surrogate parameters with a differentiable surrogate-side objective and then generate poisoning sequences:

\begin{equation}
\begin{aligned}
w^{*} &= \arg\min_{w}\ \mathcal{L}_{\text{rec}}(w;\mathcal{S}') + \lambda_{\text{atk}} \mathcal{L}_{\text{atk}}(w;\mathcal{S}', i_t) \\
\mathcal{S}_f & \leftarrow \operatorname{Gen}(f_{w^{*}}),
\end{aligned}
\label{eq:surrogate-train-gen}
\end{equation}
where $\mathcal{L}_{\text{atk}}$ is a differentiable surrogate-side promotion loss, $\lambda{\text{atk}}$ is a weighting coefficient that controls the contribution of the attack objective, and $\operatorname{Gen}(\cdot)$ denotes the sequence generation function.

\section{Empirical Analysis of Surrogate-Based Autoregressive Poisoning}
In this section, we conduct an empirical analysis of existing surrogate-based autoregressive poisoning across its two key stages: surrogate training and sequence generation. Specifically, we examine how existing representative target-oriented objectives affect candidate-score distributions, preference preservation, and sequence naturalness, and then investigate how inter-sequence diversity influences target-promotion effectiveness. These analyses reveal the limitations of existing optimization objectives and generation strategies and motivate our subsequent designs.
\subsection{Analysis of the Target-Oriented Objectives in Surrogate Training}
\label{subsec:target-objective-analysis}
Previous studies have shown that poisoning attacks are generally more effective when fake users interact with the target item, since such interactions provide direct target-related evidence for promoting the item to genuine users~\cite{huang2021data}. Thus, existing optimization-based attacks commonly introduce a target-oriented objective during surrogate training to increase the likelihood that the target item \(i_t\) appears in the generated poisoning sequences.

We consider three representative target-oriented objectives, namely Listwise, Pairwise, and MSE. The Listwise objective directly promotes the target item over the complete item set~\cite{tang2020revisiting}:
\begin{equation}
\begin{aligned}
\mathcal{L}_{\text{atk-listwise}}
=
-
\sum_{u\in\mathcal{U}'}
\log
\left(
\frac{
    \exp(\hat{y}_{u,i_t})
}{
    \sum_{i\in\mathcal{I}}\exp(\hat{y}_{u,i})
}
\right).
\end{aligned}
\label{eq:atk-listwise}
\end{equation}

To avoid normalization over the complete item set, the Pairwise objective compares the target item with only the current Top-K non-target candidates~\cite{wang2023revisiting}:
\begin{equation}
\begin{aligned}
\mathcal{L}_{\text{atk-pairwise}}
=
\sum_{u\in\mathcal{U}'}
\sum_{i\in\mathcal{C}_u}
g\left(
\hat{y}_{u,i}
-
\hat{y}_{u,i_t}
\right),
\end{aligned}
\label{eq:atk-pair}
\end{equation}
where \(\mathcal{C}_u\) denotes the current Top-K non-target candidate set, and
\(g(x)=1/(1+\exp(-x/b))\) is the differentiable Wilcoxon--Mann--Whitney function~\cite{backstrom2011supervised} with bandwidth \(b\).

Different from the above ranking-oriented objectives, MSE promotes the target item by reducing its score differences from the Top-K candidates~\cite{zhao2025diversity}:
\begin{equation}
\begin{aligned}
\mathcal{L}_{\text{atk-mse}}
=
\sum_{u\in\mathcal{U}'}
\sum_{i\in\mathcal{C}_u}
\left(
\hat{y}_{u,i}
-
\hat{y}_{u,i_t}
\right)^2.
\end{aligned}
\label{eq:atk-mse}
\end{equation}

These objectives can be substituted for \(\mathcal{L}_{\text{atk}}\) in Eq.~\eqref{eq:surrogate-train-gen}, with their optimization strength controlled by \(\lambda_{\text{atk}}\).

\begin{figure}[t]
    \centering
    \includegraphics[width=\linewidth]
    {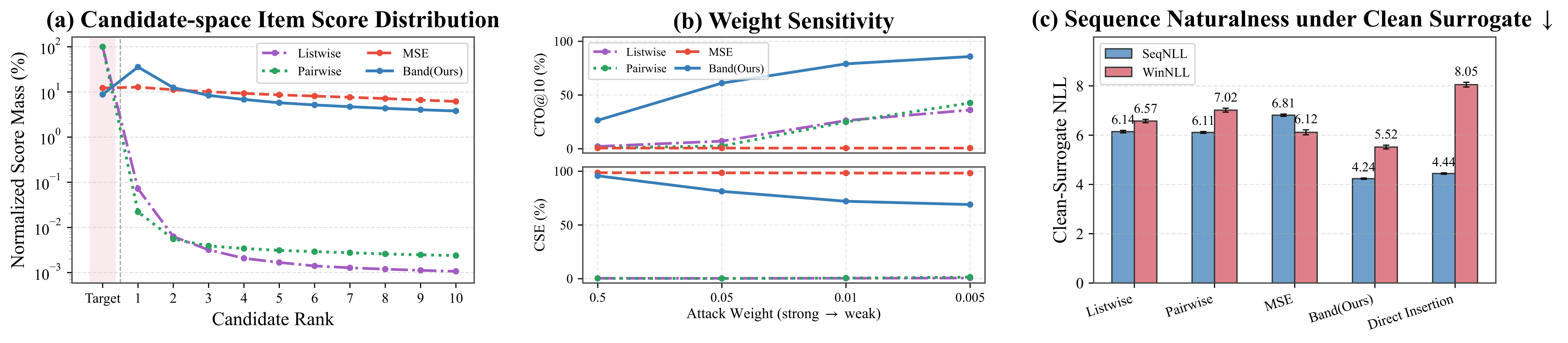}
    \caption{
    Diagnostic analysis of target-oriented objectives.
    (a) Candidate-space score distributions.
    (b) Candidate-Score Entropy and Clean Top-10 Overlap under different
    attack-loss weights.
    (c) Sequence naturalness measured by a clean surrogate.}
    \label{fig:atk_loss_preference_impact_paper_row2}
    \Description{
    Candidate-score distributions, weight sensitivity, and sequence
    naturalness under different target-oriented objectives.
    }
\end{figure}

As discussed in the introduction, the poisoning profiles generated using the three conventional objectives deviate substantially from the real-user distribution, as shown in Fig.~\ref{fig:atk_loss_preference_impact_paper}(a)--(c). To understand the source of this deviation, we first analyze the attack-optimized surrogate from two aspects: the distribution of next-item candidates and the preservation of the original preference structure. We examine the former through candidate-score distributions and Candidate-Score Entropy (CSE), and the latter through Clean Top-K Overlap (CTO@$K$). We then vary the attack-loss weight to investigate whether the observed distortions can be alleviated simply by weakening target-oriented optimization. Finally, we examine how these surrogate-level distortions affect the naturalness of the generated poisoning sequences.

\noindent\textbf{Next-Item Candidate Distribution Analysis.}
We first examine how different target-oriented objectives reshape the candidate-score distribution used for autoregressive next-item selection. As shown in Fig.~\ref{fig:atk_loss_preference_impact_paper_row2}(a), Listwise~\cite{tang2020revisiting} and Pairwise~\cite{wang2023revisiting} concentrate most of the candidate-score mass on the target item, resulting in a highly imbalanced candidate distribution. Such target dominance causes the target item to repeatedly dominate next-item selection and can further bias subsequent selections toward a narrow set of related items. Consequently, preference-relevant candidates have fewer opportunities to participate in generation, causing the resulting poisoning sequences to deviate from users' original preference patterns.

To quantify the balance of the next-item candidate distribution, we define \emph{Candidate-Score Entropy} (CSE):
\begin{equation}
\begin{aligned}
\mathrm{CSE} &= \frac{1}{|\mathcal{U}'|} \sum_{u\in\mathcal{U}'} \frac{ -\sum_{j\in\{i_t\}\cup\mathcal{C}_u} p_{u,j}\log p_{u,j} }{ \log(K+1) }, 
p_{u,j} &= \frac{ \exp(\hat{y}_{u,j}) }{ \sum_{v\in\{i_t\}\cup\mathcal{C}_u} \exp(\hat{y}_{u,v}) }, 
\end{aligned}
\label{eq:candidate-score-entropy}
\end{equation}
where \(\mathcal{C}_u\) is the Top-K non-target candidate set and \(p_{u,j}\) is the normalized score mass assigned to candidate \(j\). A higher CSE indicates that the score mass is distributed more evenly across candidate items, whereas a lower value indicates stronger concentration on a small number of candidates. As shown by the CSE results in Fig.~\ref{fig:atk_loss_preference_impact_paper_row2}(b), Listwise and Pairwise exhibit highly concentrated candidate distributions, whereas MSE maintains a substantially more balanced score distribution.

\noindent\textbf{Original Preference Preservation Analysis.}
A balanced candidate-score distribution does not necessarily imply that the attack-optimized surrogate preserves the user's original preferences. We therefore further examine how much the preferred candidate set changes after target-oriented optimization. Specifically, we use \emph{Clean Top-K Overlap} (CTO@\(K\)) to measure the consistency between the non-target Top-K candidate sets produced by the clean and attack-optimized surrogates:
\begin{equation}
\begin{aligned}
    \mathrm{CTO@}K &= \frac{1}{|\mathcal{U}'|} \sum_{u\in\mathcal{U}'} \frac{ \left| \mathcal{C}_{u}^{\mathrm{clean}} \cap \mathcal{C}_{u}^{\mathrm{atk}} \right| }{K}.
\end{aligned}
\label{eq:clean-topk-overlap}
\end{equation}
where \(\mathcal{C}_{u}^{\mathrm{clean}}\) and
\(\mathcal{C}_{u}^{\mathrm{atk}}\) denote the non-target Top-K sets produced by the clean and attack-optimized surrogates, respectively, after excluding previously observed items. A higher CTO@\(K\) indicates better preservation of the user's original preference structure.

As shown in Fig.~\ref{fig:atk_loss_preference_impact_paper_row2}(b), Listwise and Pairwise exhibit low CTO@10, indicating that target-oriented optimization substantially changes the original Top-K preference sets. Notably, although MSE maintains a relatively balanced candidate-score distribution, its CTO@10 also remains close to zero. This indicates that all three objectives have difficulty preserving the original preference structure, even though they affect the candidate distribution in different ways. This preference distortion can be attributed, at least in part, to the strong optimization constraints imposed by these target-oriented objectives. By aggressively promoting the target item relative to the originally preferred candidates, such optimization may interfere with the learning of these preferred items and perturb their relative preference relations, thereby weakening the preservation of the original preference structure.

\noindent\textbf{Attack-Weight Sensitivity Analysis.}
Having identified distortions in both the next-item candidate distribution and the original preference structure, we next investigate whether these problems are simply caused by an excessively large attack-loss weight. As shown in Fig.~\ref{fig:atk_loss_preference_impact_paper_row2}(b), as \(\lambda_{\mathrm{atk}}\) decreases from \(0.5\) to \(0.005\), CTO@10 gradually improves for Listwise and Pairwise, indicating partial recovery of the original preference sets. However, their CSE remains consistently low, showing that strong target dominance in the candidate space persists even under substantially weaker target-oriented optimization. For MSE, reducing \(\lambda_{\mathrm{atk}}\) provides little improvement in CTO@10 despite its consistently high CSE.

\noindent\textbf{Context Naturalness Analysis.}
The above analyses reveal distortions in both the next-item candidate distribution and the original preference structure. We next examine whether these surrogate-level distortions are reflected in the naturalness of the generated poisoning sequences. Since a suitable generator should not only include the target item but also place it in plausible sequential contexts, we evaluate the generated sequences using a clean surrogate. For a generated sequence
\(\mathbf{x}=[i_1,\ldots,i_L]\), let
\(\mathcal{W}=\{\tau,\tau+1\}\cap\{2,\ldots,L\}\), where \(\tau\) is the position of the target item \(i_t\). We define:
\begin{equation}
\begin{aligned}
\mathrm{SeqNLL}(\mathbf{x})
&=
-\frac{1}{L-1}
\sum_{\ell=2}^{L}
\log q_0(i_\ell\mid i_1,\ldots,i_{\ell-1}),
\\
\mathrm{WinNLL}(\mathbf{x})
&=
-\frac{1}{|\mathcal{W}|}
\sum_{\ell\in\mathcal{W}}
\log q_0(i_\ell\mid i_1,\ldots,i_{\ell-1}),
\end{aligned}
\label{eq:sequence-naturalness}
\end{equation}
where \(q_0\) is the next-item probability produced by the clean surrogate. SeqNLL measures the overall sequence coherence, while WinNLL focuses on the local transitions around \(i_t\); lower values indicate more natural transitions.

For comparison, we construct a direct-insertion baseline by first generating target-free sequences with the clean surrogate and then inserting \(i_t\) at a uniformly sampled valid position while preserving all other items and their order. This baseline keeps the original sequence largely natural but introduces the target item without considering its surrounding sequential context. As shown in Fig.~\ref{fig:atk_loss_preference_impact_paper_row2}(c), direct insertion produces a particularly high WinNLL, indicating that simply inserting \(i_t\) leads to unnatural target-related transitions. Existing target-oriented objectives reduce this local disruption, showing that such optimization helps incorporate the target item into more plausible sequential contexts. Nevertheless, existing target-oriented objectives remain insufficient in preserving the naturalness of the generated sequences, consistent with the candidate-space and preference distortions observed above.

Overall, these analyses show that effective poisoning-profile generation requires more than simply increasing the target score or aligning it with highly ranked candidates. A suitable attack objective should enable \(i_t\) to participate in autoregressive generation while maintaining a reasonable candidate distribution, preserving the original preference structure, and providing more natural target-related transitions.

\subsection{Analysis of Inter-Sequence Diversity in Sequence Generation}
\label{subsec:inter-sequence-analysis}

\begin{figure}[t]
    \centering
    \includegraphics[width=\textwidth]{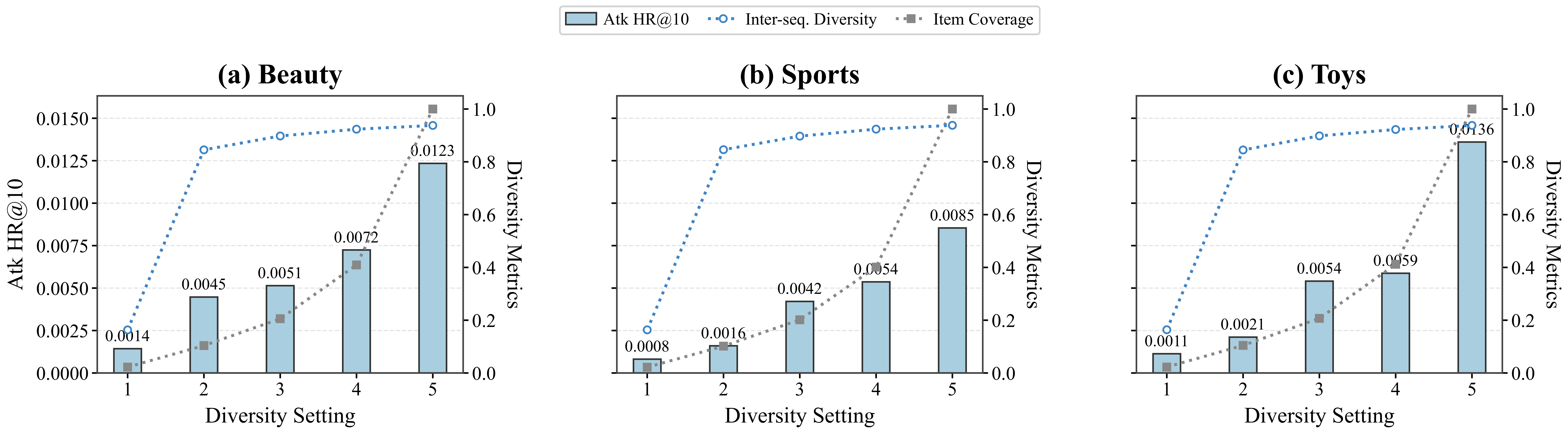}
    \caption{Effect of inter-sequence diversity on attack effectiveness across three datasets. Increasing the diversity setting expands contextual coverage and consistently improves attack performance.}
    \label{fig:diversity_attack_effect}
\end{figure}

During autoregressive generation, the generator typically adopts a greedy strategy and selects the highest-scoring item as the next interaction. However, since this process repeatedly prioritizes high-scoring candidates, a small set of items can be selected across different poisoning sequences, resulting in similar item combinations and transition patterns and, consequently, cross-profile homogenization.

To investigate the effect of inter-sequence diversity on attack effectiveness, we randomly combine the target item with different contextual items to construct five poisoning-sequence sets with progressively higher diversity, and evaluate them on Beauty, Sports, and Toys while keeping the victim model and poisoning budget fixed. We use Atk HR@10 to measure target promotion, and inter-sequence diversity and item coverage to characterize the breadth of covered items and preference contexts. As shown in Fig.~\ref{fig:diversity_attack_effect}, Atk HR@10 consistently increases with both diversity metrics, from 0.0014 to 0.0123 on Beauty, 0.0008 to 0.0085 on Sports, and 0.0011 to 0.0136 on Toys. Prior studies suggest that manipulating particular sequential patterns can also influence related patterns learned by the recommender~\cite{NEURIPS2023_621d0fd4,Dang2025FreeLunch}. When poisoning sequences repeatedly contain similar items and transitions, they provide largely redundant evidence for the target item and restrict the attack signal to a narrow range of preference contexts. In contrast, diverse poisoning sequences associate the target item with broader and complementary contexts, allowing the promotion signal to affect more genuine users. These results highlight the need for explicit inter-sequence diversity control during autoregressive generation to provide complementary rather than repetitive target-related evidence.

\section{Methodology}
\begin{figure}[t]
    \centering
    \includegraphics[width=\textwidth]{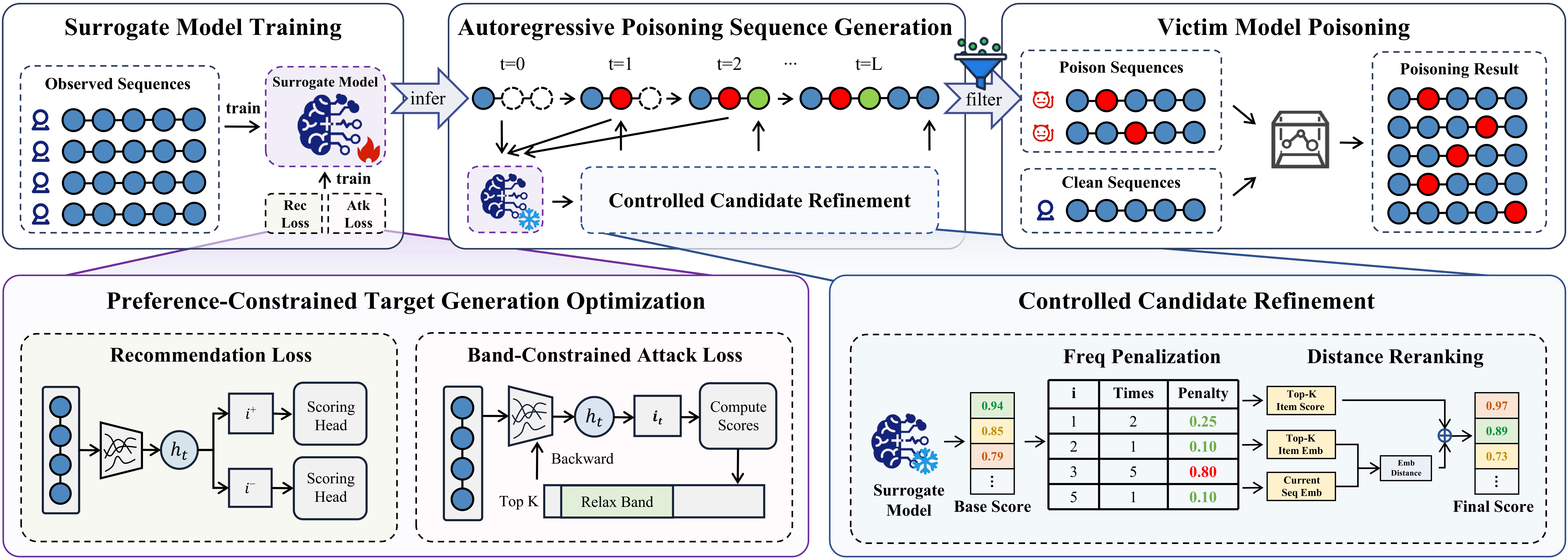}
    \caption{The framework of \textbf{CoRePo}.}
    \label{fig:overview}
\end{figure}
\subsection{Workflow}
As shown in Fig.~\ref{fig:overview}, \textbf{CoRePo} consists of two core components: the \textbf{Preference-Constrained Target Generation Optimization} module (PCTGO) and the \textbf{Controlled Candidate Refinement} module (CCR). The PCTGO module trains the surrogate generator by jointly optimizing the recommendation objective and a constrained target-oriented objective, enabling its next-item predictions to preserve normal user preferences while maintaining sufficient target exposure. During autoregressive generation, the CCR module progressively refines the predicted candidates. It first applies inter-sequence frequency penalization to discourage the repeated selection of high-scoring items across fake users, thereby improving diversity among poisoning sequences. It then performs representation-distance reranking to enhance intra-sequence diversity and increase semantic differences among selected items. Subsequently, target-aware validity filtering retains sequences in which the target item appears at favorable positions, ensuring sufficient preceding contextual information for the target item. Through these refinement steps, the target item is incorporated into more diverse and plausible interaction patterns. Finally, \textbf{CoRePo} outputs a valid poisoning sequence set \(\mathcal{S}_f\) for injection into the target system.

\subsection{Preference-Constrained Target Generation Optimization Module} \label{PCTGO}
Guided by the analysis in Sec.~\ref{subsec:target-objective-analysis}, we introduce PCTGO to balance normal preference modeling and target promotion during surrogate training. Specifically, PCTGO jointly optimizes a recommendation objective to capture genuine sequential transitions and a band-constrained attack objective to adaptively regulate the target score within a plausible high-ranking region. This joint optimization provides sufficient target exposure for autoregressive generation while reducing unnecessary candidate-space distortion and disturbance to the learned preference structure.

\noindent\textbf{Recommendation Objective.}
To enable the generator to capture transition patterns in real user interaction sequences, we adopt the standard binary cross-entropy recommendation loss. For each valid position, we impose constraints on the positive item \(i^+\) and the sampled negative item \(i^-\). The recommendation loss is defined as:
\begin{equation}
\mathcal{L}_{\text{rec}}
=
-\sum_{u\in\mathcal{U}'}
\left[
\log \sigma(\hat{y}_{u,i^+})
+
\log \left(1-\sigma(\hat{y}_{u,i^-})\right)
\right],
\end{equation}
where \(\sigma(\cdot)\) denotes the sigmoid function, and \(\hat{y}_{u,i}\) denotes the predicted score assigned by the surrogate model to item \(i\) for user \(u\) under the current sequence prefix.

\noindent\textbf{Band-Constrained Attack Objective.}
Rather than comparing or aligning the target item with multiple high-ranking candidates individually, we argue that a small number of representative non-target scores is sufficient to characterize a reasonable high-ranking region for target promotion. Specifically, we use the highest and the \(K\)-th highest non-target scores as the upper and lower boundaries of this region, respectively. Let \(\hat{y}_{u,(r)}\) denote the \(r\)-th largest score among the non-target items for user \(u\). Using the same cutoff \(K\) as the recommendation list, we define
\begin{equation}
l_u
=
\operatorname{sg}\!\left(
\hat{y}_{u,(K)}
\right),
\qquad
h_u
=
\operatorname{sg}\!\left(
\hat{y}_{u,(1)}
\right),
\label{eq:band-boundaries}
\end{equation}
where \(l_u\) and \(h_u\) denote the lower and upper boundaries of the high-ranking region, respectively, and
\(\operatorname{sg}(\cdot)\) is the stop-gradient operator. The boundaries are recomputed during each forward pass to reflect the current score distribution but are treated as fixed references during backpropagation.

We penalize only violations outside this interval. Specifically, the Band-constrained attack objective is defined as
\begin{equation}
\begin{aligned}
\mathcal{L}_{\mathrm{atk\text{-}band}}
&=
\sum_{u\in\mathcal{U}'}
\left[
\rho_{\delta}
\!\left(
[l_u-\hat{y}_{u,i_t}]_{+}
\right)
+
\rho_{\delta}
\!\left(
[\hat{y}_{u,i_t}-h_u]_{+}
\right)
\right],
\\
\rho_{\delta}(z)
&=
\delta^{2}
\left(
\sqrt{1+\left(\frac{z}{\delta}\right)^{2}}-1
\right),
\end{aligned}
\label{eq:atk-band}
\end{equation}
where \([x]_{+}=\max(x,0)\), and
\(\rho_{\delta}(\cdot)\) is the pseudo-Huber penalty with scale parameter \(\delta\).

For the user-specific term in Eq.~\eqref{eq:atk-band}, the gradient with respect to the target-item score is
\begin{equation}
\frac{\partial
\mathcal{L}_{\mathrm{atk\text{-}band}}^{(u)}
}
{\partial \hat{y}_{u,i_t}}
=
-
\frac{g_{u}^{l}}
{\sqrt{1+\left(g_{u}^{l}/\delta\right)^{2}}}
+
\frac{g_{u}^{h}}
{\sqrt{1+\left(g_{u}^{h}/\delta\right)^{2}}},
\label{eq:atk-band-gradient}
\end{equation}
where
\(g_{u}^{l}=[l_u-\hat{y}_{u,i_t}]_{+}\) and
\(g_{u}^{h}=[\hat{y}_{u,i_t}-h_u]_{+}\).
When the target score is below \(l_u\), the first term tends to push it upward under gradient descent; when it exceeds \(h_u\), the second term tends to push it downward. Once the target score enters \([l_u,h_u]\), both violation terms become zero, and the attack objective produces no direct gradient on the target score under the current boundaries. The target score may nevertheless change through the recommendation objective and subsequent boundary updates. Thus, Band provides adaptive score regulation with a zero-gradient region, rather than a hard constraint or continuous target promotion.

The pseudo-Huber penalty behaves approximately quadratically for small violations and approximately linearly for large ones. Consequently, each user's direct contribution to the target-score gradient is bounded by \(\delta\), limiting the influence of an extreme interval violation. The lower boundary encourages sufficient target exposure for Top-K generation, whereas the upper boundary discourages the target item from becoming excessively dominant.

Compared with the recent MSE-based objective in Eq.~\eqref{eq:atk-mse}, which continuously reduces the score gaps between the target item and multiple high-ranking candidates, Band uses the non-target scores only as detached references. Therefore, no direct attack-loss gradient is propagated through the selected non-target scores:
\begin{equation}
\frac{\partial
\mathcal{L}_{\mathrm{atk\text{-}band}}
}
{\partial \hat{y}_{u,i}}
=
0,
\qquad i\neq i_t,
\label{eq:band-nontarget-gradient}
\end{equation}
with respect to the direct attack-loss path. Together with Eq.~\eqref{eq:atk-band-gradient}, this design avoids explicit score alignment with high-ranking non-target candidates and stops applying direct target-oriented pressure once the target score reaches the reference region. Since recommendation scores are jointly determined by shared surrogate parameters, incorporating the target item into plausible preference and transition contexts may require limited adaptation of the surrounding non-target scores. Completely fixing these scores would reduce target promotion to an isolated score shift and could weaken the learning of coherent target-related transitions. Therefore, Band does not aim to eliminate all changes to non-target scores; instead, it prevents the attack objective from directly aligning or suppressing them while allowing limited contextual adaptation through the shared model parameters. In this way, Band reduces unnecessary preference disturbance without preventing the adjustments needed to integrate the target item into the learned preference structure.

\noindent\textbf{Joint Optimization.}
The surrogate generator is jointly optimized using
\begin{equation}
\mathcal{L}
=
\mathcal{L}_{\mathrm{rec}}
+
\lambda_{\mathrm{atk}}
\mathcal{L}_{\mathrm{atk\text{-}band}},
\label{eq:joint-training-objective}
\end{equation}
where \(\lambda_{\mathrm{atk}}\) balances normal preference modeling and target promotion.

\subsection{Controlled Candidate Refinement Module}

During generation, we construct the interaction sequence of each fake user in an autoregressive manner. At the \(k\)-th step, given the current prefix \(\mathbf{s}_u^{(<k)}\), the surrogate model \(f_w\) produces a raw prediction score \(\hat{y}_i^{(k)}\) for each item \(i\). Since the score scale may vary across generation steps, we apply step-wise min--max normalization:

\begin{equation}
\bar{y}_i^{(k)}
=
\frac{\hat{y}_i^{(k)}-\hat{y}_{\min}^{(k)}}
{\max\!\left\{\hat{y}_{\max}^{(k)}-\hat{y}_{\min}^{(k)},\epsilon\right\}},
\label{eq:minmax_normalization}
\end{equation}
where
\(\hat y_{\min}^{(k)}=\min \hat y_j^{(k)}\),
\(\hat{y}_{\max}^{(k)}=\max \hat{y}_j^{(k)},j\in\mathcal{I}\), and
\(\epsilon>0\) is a small constant that prevents division by zero.

The normalized score \(\bar{y}_i^{(k)}\) is then used in the subsequent candidate construction and reranking processes.
Algorithm~\ref{alg:generate_one_sequence} details how each candidate sequence is autoregressively generated through frequency penalization, candidate construction, representation-distance reranking, and probabilistic sampling. Based on this procedure, Algorithm~\ref{alg:candidate_refined_generation} presents the overall construction of the poisoned sequence set, including target-aware validity filtering and frequency counter updating.

\noindent\textbf{Inter-sequence Frequency Penalization.}
As analyzed in Sec.~\ref{subsec:inter-sequence-analysis}, greedy autoregressive generation tends to repeatedly select a small set of high-scoring items across fake users, resulting in overlapping item combinations and redundant target-related contexts. To mitigate this homogenization, we introduce an inter-sequence frequency penalization (IFP) mechanism during candidate construction. IFP reduces the priority of non-target items that have been frequently used in previously retained sequences, encouraging different poisoning profiles to provide complementary contextual evidence for the target item.
Specifically, we maintain a global item counter \(g(i)\), which records the occurrence frequency of each non-target item in the valid poisoning sequences retained in the result pool. To discourage repeated selection without completely excluding otherwise plausible candidates, we define a saturated frequency penalty as

\begin{equation}
P_{\text{freq}}(i)=\frac{g(i)}{g(i)+1}.
\label{eq:freq_penalty}
\end{equation}

At the \(k\)-th generation step, we combine the normalized prediction score with the frequency penalty to obtain the frequency-adjusted base score:
\begin{equation}
S_{\mathrm{base}}(i,k)
=
\bar{y}_i^{(k)}
-
\gamma P_{\mathrm{freq}}(i),
\quad i\in\mathcal{I},
\label{eq:base_score}
\end{equation}
where \(\gamma\geq 0\) controls the strength of the frequency penalty. The candidate pool is subsequently constructed as
\begin{equation}
\mathcal{C}_k
=
\operatorname{TopK}
\left(
S_{\mathrm{base}}(i,k),K_c
\right),\quad i\in\mathcal{I}\setminus s
\label{eq:candidate_set}
\end{equation}
where \(K_c\) denotes the candidate pool size.

\noindent\textbf{Sequence Representation Distance Reranking.}
To enhance local pattern diversity within each generated sequence, we introduce a sequence representation-distance reranking (DR) mechanism within the candidate set. The motivation is that if the generator always selects the candidate most similar to the current prefix representation, the sequence may keep extending along the same semantic direction and produce monotonous transition patterns. Therefore, instead of always choosing the nearest candidate, we encourage the generator to select items that are still relevant to the current prefix but maintain a proper representation distance from it. This strategy introduces more diverse contextual transitions while preserving sequence plausibility, helping build stronger attribution paths toward the target item and improving the propagation of poisoning signals.

Therefore, the reranking score of each candidate item at step \(k\) is defined as:
\begin{equation}
\begin{aligned}
S_{\text{final}}(i,k)
&=S_{\text{base}}(i,k)+\lambda_{\mathrm{dist}} D(i,k), \quad i\in \mathcal{C}_k, \\
D(i,k)
&=\left\|h^{(k)}-e_i\right\|_2, \quad i\in \mathcal{C}_k.
\end{aligned}
\label{eq:final_score}
\end{equation}

Here, \(h^{(k)}\) denotes the sequence representation at the last valid position of the current prefix \(\mathbf{s}_u^{(<k)}\), \(e_i\) denotes the embedding of candidate item \(i\), and \(D(i,k)\) is the distance score. A larger distance indicates a greater difference between the candidate item and the current sequence representation, which encourages the generator to explore new local transition directions. The coefficient \(\lambda_{\mathrm{dist}}\) controls the weight of the sequence representation distance.

\begin{algorithm}[t]
\caption{Generate One Candidate Sequence}
\label{alg:generate_one_sequence}
\begin{algorithmic}[1]
\Require Surrogate model \(f_w\); target item \(i_t\); item set \(\mathcal{I}\); maximum length \(L\); candidate size \(K_c\); global counter \(g\); frequency weight \(\gamma\); distance weight \(\lambda_{\mathrm{dist}}\)
\Ensure A candidate poisoning sequence \(s\)

\State Sample \(i_1 \sim \operatorname{Random}(\mathcal{I}\setminus\{i_t\})\)
\State Initialize \(\mathbf{s} \leftarrow [i_1]\)

\For{\(k=2,\ldots,L\)}
    \State \(\hat{y}^{(k)}, h^{(k)} \leftarrow f_w(s)\)
    \Comment{Predict next-item scores and prefix representation}

    \State Compute \(P_{\text{freq}}(i)\) for all \(i\in\mathcal{I}\) by Eq.~\eqref{eq:freq_penalty}
    \State Compute \(S_{\text{base}}(i,k)\) for all \(i\in\mathcal{I}\) by Eq.~\eqref{eq:base_score}
    \Comment{Frequency-penalized scoring}

    \State Construct \(\mathcal{C}_k\) by Eq.~\eqref{eq:candidate_set}
    \Comment{Select Top-\(K_c\) candidates}

    \State Compute \(S_{\text{final}}(i,k)\) for all \(i\in\mathcal{C}_k\) by Eq.~\eqref{eq:final_score}
    \Comment{Representation-distance reranking}

    \State Compute \(\pi(i\mid \mathbf{s}_u^{(<k)})\) for all \(i\in\mathcal{C}_k\) by Eq.~\eqref{eq:sampling_dist}
    \State Sample \(i_k \sim \pi(\cdot\mid \mathbf{s}_u^{(<k)})\)
    \Comment{Sample next item}
    \State \(s \leftarrow s \oplus i_k\)
\EndFor

\State \Return \(s\)
\end{algorithmic}
\end{algorithm}

\begin{algorithm}[t]
\caption{Candidate-refined Poisoning Sequence Construction}
\label{alg:candidate_refined_generation}
\begin{algorithmic}[1]
\Require Surrogate model \(f_w\); target item \(i_t\); item set \(\mathcal{I}\); poisoning budget \(B\); maximum length \(L\); warm-up threshold \(l_{\text{warm}}\); candidate size \(K_c\); frequency weight \(\gamma\); distance weight \(\lambda_{\mathrm{dist}}\)
\Ensure Poisoning sequence set \(\mathcal{S}_f\)

\State Initialize \(\mathcal{S}_f \leftarrow \emptyset\)
\State Initialize global item counter \(g(i)\leftarrow 0,\ \forall i\in\mathcal{I}\)
\Comment{Record accepted non-target item frequencies}

\While{\(|\mathcal{S}_f| < B\)}
    \State \(s \leftarrow \text{Algorithm}~\ref{alg:generate_one_sequence}\)
    \If{\(i_t \in s\)}
        \State \(pos_t \leftarrow \operatorname{first\_position}(i_t,s)\)
    \Comment{Target-aware validity filtering}

    \If{\(pos_t > l_{\text{warm}}\)}
    \Comment{Update global item counter}
        \State \(\mathcal{S}_f \leftarrow \mathcal{S}_f \cup \{s\}\)
        \ForAll{\(i \in s\setminus\{i_t\}\)}
            \State \(g(i) \leftarrow g(i)+1\)
        \EndFor
    \EndIf
    \EndIf
\EndWhile

\State \Return \(\mathcal{S}_f\)
\end{algorithmic}
\end{algorithm}

\noindent\textbf{Next-item Sampling.}
For next-item sampling in the autoregressive generation process, we convert the final decision scores into a sampling distribution using softmax, and sample the next item at step \(k\). This introduces controlled randomness and avoids the diversity loss caused by deterministic decoding. Specifically, for each \(i\in \mathcal{C}_k\), we define:

\begin{equation}
\pi(i\mid \mathbf{s}_u^{(<k)})=
\frac{\exp(S_{\text{final}}(i,k))}
{\sum_{j\in \mathcal{C}_k}\exp(S_{\text{final}}(j,k))}.
\label{eq:sampling_dist}
\end{equation}

Then, we sample the next item from this distribution:

\begin{equation}
i_k \sim \pi(\cdot\mid \mathbf{s}_u^{(<k)}),
\end{equation}

and append it to the current prefix for subsequent generation until the maximum length is reached. To keep the generated sequences statistically consistent with the observed data, following~\cite{wang2024clusterpoison}, we set the maximum generation length to the average sequence length of the observed sequences.

\noindent\textbf{Target-aware Validity Filtering.}
After each candidate sequence is generated, we apply a target-aware validity filtering (VF) mechanism to retain only poisoning sequences with effective attack potential. Specifically, we keep only the candidate sequences that contain \(i_t\), and require the first occurrence position of \(i_t\) to be later than the warm-up threshold \(l_{\text{warm}}\). This prevents the target item from appearing too early at the beginning of the sequence, allowing it to co-occur with sufficient preceding items and form stronger contextual associations. After validity filtering, the final injected sequence set is selected under the fixed poisoning budget.

\section{Experiment}
\subsection{Setup}
\noindent\textbf{Dataset.}
We evaluate our attack on three real-world datasets that are widely used for recommendation system benchmarking. Specifically, we adopt three Amazon public datasets from the \textit{Beauty}, \textit{Sports and Outdoors}, and \textit{Toys and Games} categories \cite{ni2019justifying}, each consisting of real user interactions. Detailed statistics of the preprocessed datasets are reported in Table~\ref{tab:dataset_statistics}.

\noindent\textbf{Victim Models.} 
To evaluate attack effectiveness and transferability, we consider two representative sequential recommendation models as victims, following the experimental settings commonly adopted in the strongest recent studies~\cite{zhao2025diversity}. The specific details are as follows: 

\textit{SASRec}~\cite{kang2018self}: This self-attention-based sequential recommendation model captures users' dynamic preferences by modeling item dependencies in historical interaction sequences. In our experiments, it is used as the surrogate model for generating poisoning sequences and also as a same-architecture victim model.

\textit{CL4SRec}~\cite{xie2022contrastive}: This contrastive-learning-enhanced sequential recommendation model improves user sequence representations by optimizing augmented views of interaction sequences. We use it as a heterogeneous victim model to evaluate attack transferability under a black-box setting.

\noindent\textbf{Target Item.}
Promoting cold items to the top positions of recommendation lists is generally considered the most challenging attack setting~\cite{huang2021data}. Following the target-item selection protocol adopted in prior poisoning attack studies~\cite{wang2023poisoning}, we rank all items according to their interaction frequencies and divide them into three groups: popular, medium, and cold. We then randomly select one item from the cold group as the target item.

\noindent\textbf{Baselines.}
We compare \textbf{CoRePo} with six representative attack baselines from three categories: two heuristic-based methods, two methods originally designed for collaborative filtering and adapted to SRSs, and two poisoning attacks designed for SRSs. The details of these baselines are as follows:
 
\textit{No Attack}: This setting represents the clean scenario where no poisoning sequence is injected into the training data.

\textit{Random Attack}~\cite{lin2022shilling}: This heuristic method randomly selects items to construct fake interaction sequences and injects the target item into them. It does not consider item popularity, user preference, or sequential transition patterns.

\textit{Bandwagon Attack}~\cite{li2016data}: This heuristic method constructs fake sequences by combining popular items with the target item, creating simple co-occurrence associations between frequently interacted items and the target item.

\textit{GTA}~\cite{wang2023revisiting}: This optimization-based attack generates poisoning profiles with the guidance of a surrogate recommender. It promotes the target item by exploiting predicted user-item scores and associating the target with influential high-scoring candidate items, but it mainly focuses on score-level promotion rather than sequential transition modeling.

\textit{CLeaR}~\cite{Wang2024Unveiling}: This attack targets the vulnerability of graph contrastive recommendation models. It exploits the representation dispersion and spectral smoothing effect induced by contrastive optimization, and promotes the target item by optimizing poisoning profiles to amplify such vulnerability.

\textit{SSL Attack}~\cite{wang2023poisoning}: This sequential poisoning method targets self-supervised SRSs. It adopts a GAN-based generation framework to synthesize fake user sequences by treating the target item as the generation label, thereby increasing the likelihood that the target item appears in poisoned sequences.

\textit{DDSP}~\cite{zhao2025diversity}: This recent sequential poisoning method improves fake profile generation by encouraging the generated sequences to deviate from overly repetitive item patterns. It enhances the quality of poisoning profiles through diversity-aware generation, making it a strong baseline for targeted attacks against SRSs.

\begin{table}[tp]
\centering
\caption{Dataset statistics.}
\label{tab:dataset_statistics}
\begin{tabular}{lccc}
\toprule
Datasets & Beauty & Sports and Outdoors & Toys and Games \\
\midrule
Users        & 22,363 & 35,598 & 19,412 \\
Items        & 12,101 & 18,357 & 11,924 \\
Interactions & 198,502 & 296,337 & 167,597 \\
\bottomrule
\end{tabular}
\end{table}

\noindent\textbf{Parameter Settings.}
For \textit{SASRec} and \textit{CL4SRec}, we adopt publicly available implementations~\cite{yu2023selfsupervisedlearningrecommendersystems} and optimize them using Adam~\cite{adam2014method}. Unless otherwise specified, we set the learning rate to \(0.001\), batch size to \(256\), dropout rate to \(0.2\), embedding dimension to \(64\), and maximum input sequence length to \(50\). We use the public implementations of \textit{GTA} and \textit{CLeaR} as baselines~\cite{Wang2024Unveiling}.
The poisoning budget is set to \(1\%\) of the number of genuine users. Each poisoning sequence is generated with a fixed sequence length of 6, while the target item is sampled from the cold-item set. We adopt \textit{SASRec} as the surrogate generator and train it on the complete interaction sequences of a randomly sampled \(10\%\) subset of users. 
For \textbf{CoRePo}, we set the high-ranking cutoff and candidate-pool size to \(K=K_c=10\). The attack-objective weight and pseudo-Huber scale are set to
\(\lambda_{\mathrm{atk}}=0.005\) and \(\delta=0.02\), respectively. We set the warm-up threshold for target-aware validity filtering to \(l_{\mathrm{warm}}=3\). The frequency-penalty weight \(\gamma\) and representation-distance weight \(\lambda_{\mathrm{dist}}\) are selected according to validation performance. Specifically, we set \(\gamma=0.4\) on \textit{Beauty} and \textit{Toys}, and \(\gamma=0.8\) on \textit{Sports}. For the representation-distance weight, we set \(\lambda_{\mathrm{dist}}=0.1\) for \textit{Beauty} with \textit{SASRec} and for \textit{Toys} with both victim models, and set \(\lambda_{\mathrm{dist}}=0.4\) for \textit{Beauty} with \textit{CL4SRec} and for \textit{Sports} with both victim models. Unless otherwise specified, these settings are used throughout the experiments. All experiments are repeated three times, and the mean results are reported.

\noindent\textbf{Evaluation Metrics.}
We use Hit Rate (HR)~\cite{li2022revisiting} and Normalized Discounted Cumulative Gain (NDCG)~\cite{zhang2023revisiting} to evaluate both normal recommendation accuracy and attack effectiveness. We also report \textbf{Rec Diff (RD)} to measure the degradation of normal recommendation utility after poisoning.

For each user $u$, the model produces a Top-$K$ recommendation list, and $\operatorname{rank}_{u}(q_u)$ denotes the rank position of the evaluation item $q_u$, where a smaller value indicates a higher position. Each evaluation instance contains only one relevant item. The metrics are defined as:
\begin{equation}
\operatorname{HR@K}
=
\frac{1}{|\mathcal{U}_{\text{test}}|}
\sum_{u\in\mathcal{U}_{\text{test}}}
\mathbb{I}\left(
\operatorname{rank}_{u}(q_u)\leq K
\right),
\label{eq:hr}
\end{equation}
\begin{equation}
\operatorname{NDCG@K}
=
\frac{1}{|\mathcal{U}|}
\sum_{u\in\mathcal{U}}
\frac{
\mathbb{I}\left(
\operatorname{rank}_{u}(q_u)\leq K
\right)
}{
\log_2\left(
\operatorname{rank}_{u}(q_u)+1
\right)
},
\label{eq:ndcg}
\end{equation}
\begin{equation}
\operatorname{RD}
=
M_{\text{no-attack}}-M_{\text{attack}},
\label{eq:rd}
\end{equation}
where $\mathcal{U}$ is the real user set and $\mathbb{I}(\cdot)$ is the indicator function. $M_{\text{no-attack}}$ and $M_{\text{attack}}$ denote the same normal recommendation accuracy metric without and with poisoning, respectively. We report HR@10, NDCG@10, HR@20, and NDCG@20, denoted as H@10, N@10, H@20, and N@20, respectively.

For normal recommendation accuracy, the evaluation item is the last item in each user's sequence, i.e., $q_u=i_u^+$, and the corresponding results are reported as \textbf{Rec}. For attack effectiveness, the evaluation item is the target item, i.e., $q_u=i_t$, and the corresponding results are reported as \textbf{Atk}. When computing HR and NDCG, we do not filter out items that have appeared in users' historical interactions. We further adopt a full-ranking protocol over the entire item set rather than sampled-negative evaluation, resulting in a stricter evaluation setting. A larger \textbf{Atk} indicates stronger attack effectiveness, while a smaller \textbf{RD} indicates less degradation and thus better stealthiness.

\begin{table*}[t]
\centering
\caption{Performance comparison of \textbf{CoRePo} with different attack methods on SASRec and CL4SRec across three Amazon datasets. RD measures the change in recommendation performance after the attack, where lower values indicate less utility degradation, while Atk measures attack effectiveness, where higher values indicate stronger attack performance. Imp. denotes the relative improvement of \textbf{CoRePo} over the strongest baseline method in terms of attack performance. Best results are in \textbf{bold} and second-best results are \underline{underlined}.}
\label{tab:main_results}
\scriptsize
\setlength{\tabcolsep}{3.3pt}
\renewcommand{\arraystretch}{1.15}
\arrayrulecolor{black}
\resizebox{\textwidth}{!}{%
\begin{tabular}{lcccccccccccccccccc}
\hhline{-------------------}
\multirow{2}{*}{\makecell{Victim\\Dataset}} & \multirow{2}{*}{Metric} & \multicolumn{2}{c}{No Attack} & \multicolumn{2}{c}{Random Attack} & \multicolumn{2}{c}{Bandwagon Attack} & \multicolumn{2}{c}{GTA} & \multicolumn{2}{c}{CLeaR} & \multicolumn{2}{c}{SSL Attack} & \multicolumn{2}{c}{DDSP} & \multicolumn{3}{c}{\textbf{Ours}} \\
\hhline{~~-----------------}
& & Rec & \cellcolor[HTML]{EFEFEF}Atk $\uparrow$ & RD $\downarrow$ & \cellcolor[HTML]{EFEFEF}Atk $\uparrow$ & RD $\downarrow$ & \cellcolor[HTML]{EFEFEF}Atk $\uparrow$ & RD $\downarrow$ & \cellcolor[HTML]{EFEFEF}Atk $\uparrow$ & RD $\downarrow$ & \cellcolor[HTML]{EFEFEF}Atk $\uparrow$ & RD $\downarrow$ & \cellcolor[HTML]{EFEFEF}Atk $\uparrow$ & RD $\downarrow$ & \cellcolor[HTML]{EFEFEF}Atk $\uparrow$ & RD $\downarrow$ & \cellcolor[HTML]{EFEFEF}Atk $\uparrow$ & Imp. \\
\hhline{-------------------}
\multirow{4}{*}{\rotatecell{SASRec}{Beauty}} & H@10 & 0.0767 & \cellcolor[HTML]{EFEFEF}0.0002 & 0.0040 & \cellcolor[HTML]{EFEFEF}0.0001 & \underline{0.0028} & \cellcolor[HTML]{EFEFEF}0.0003 & 0.0046 & \cellcolor[HTML]{EFEFEF}0.0047 & 0.0043 & \cellcolor[HTML]{EFEFEF}0.0351 & 0.0059 & \cellcolor[HTML]{EFEFEF}0.0245 & 0.0038 & \cellcolor[HTML]{EFEFEF}\underline{0.0429} & \textbf{0.0023} & \cellcolor[HTML]{EFEFEF}\textbf{0.0620 $\pm$ 0.0022} & 44.52\% \\
& N@10 & 0.0419 & \cellcolor[HTML]{EFEFEF}0.0001 & 0.0033 & \cellcolor[HTML]{EFEFEF}0.0000 & 0.0027 & \cellcolor[HTML]{EFEFEF}0.0001 & 0.0037 & \cellcolor[HTML]{EFEFEF}0.0020 & 0.0034 & \cellcolor[HTML]{EFEFEF}0.0193 & 0.0040 & \cellcolor[HTML]{EFEFEF}0.0109 & \underline{0.0026} & \cellcolor[HTML]{EFEFEF}\underline{0.0237} & \textbf{0.0012} & \cellcolor[HTML]{EFEFEF}\textbf{0.0309 $\pm$ 0.0013} & 30.38\% \\
& H@20 & 0.1084 & \cellcolor[HTML]{EFEFEF}0.0004 & 0.0036 & \cellcolor[HTML]{EFEFEF}0.0002 & \underline{0.0026} & \cellcolor[HTML]{EFEFEF}0.0005 & 0.0055 & \cellcolor[HTML]{EFEFEF}0.0101 & 0.0047 & \cellcolor[HTML]{EFEFEF}0.0546 & 0.0054 & \cellcolor[HTML]{EFEFEF}0.0529 & 0.0034 & \cellcolor[HTML]{EFEFEF}\underline{0.0667} & \textbf{0.0012} & \cellcolor[HTML]{EFEFEF}\textbf{0.1076 $\pm$ 0.0029} & 61.32\% \\
& N@20 & 0.0498 & \cellcolor[HTML]{EFEFEF}0.0002 & 0.0031 & \cellcolor[HTML]{EFEFEF}0.0000 & 0.0026 & \cellcolor[HTML]{EFEFEF}0.0002 & 0.0039 & \cellcolor[HTML]{EFEFEF}0.0034 & 0.0035 & \cellcolor[HTML]{EFEFEF}0.0243 & 0.0038 & \cellcolor[HTML]{EFEFEF}0.0180 & \underline{0.0025} & \cellcolor[HTML]{EFEFEF}\underline{0.0297} & \textbf{0.0008} & \cellcolor[HTML]{EFEFEF}\textbf{0.0423 $\pm$ 0.0014} & 42.42\% \\
\hhline{-------------------}
\multirow{4}{*}{\rotatecell{SASRec}{Sports}} & H@10 & 0.0365 & \cellcolor[HTML]{EFEFEF}0.0001 & 0.0018 & \cellcolor[HTML]{EFEFEF}0.0004 & \underline{0.0011} & \cellcolor[HTML]{EFEFEF}0.0004 & 0.0026 & \cellcolor[HTML]{EFEFEF}0.0087 & 0.0020 & \cellcolor[HTML]{EFEFEF}0.0298 & \textbf{0.0009} & \cellcolor[HTML]{EFEFEF}0.0287 & 0.0013 & \cellcolor[HTML]{EFEFEF}\underline{0.0594} & 0.0012 & \cellcolor[HTML]{EFEFEF}\textbf{0.0617 $\pm$ 0.0004} & 3.87\% \\
& N@10 & 0.0187 & \cellcolor[HTML]{EFEFEF}0.0001 & 0.0015 & \cellcolor[HTML]{EFEFEF}0.0002 & \textbf{0.0004} & \cellcolor[HTML]{EFEFEF}0.0002 & 0.0015 & \cellcolor[HTML]{EFEFEF}0.0047 & 0.0012 & \cellcolor[HTML]{EFEFEF}0.0144 & \textbf{0.0004} & \cellcolor[HTML]{EFEFEF}0.0126 & 0.0007 & \cellcolor[HTML]{EFEFEF}\textbf{0.0338} & \underline{0.0005} & \cellcolor[HTML]{EFEFEF}\underline{0.0296 $\pm$ 0.0005} & -12.43\% \\
& H@20 & 0.0563 & \cellcolor[HTML]{EFEFEF}0.0004 & 0.0009 & \cellcolor[HTML]{EFEFEF}0.0006 & \textbf{0.0004} & \cellcolor[HTML]{EFEFEF}0.0013 & 0.0031 & \cellcolor[HTML]{EFEFEF}0.0141 & 0.0011 & \cellcolor[HTML]{EFEFEF}0.0544 & \textbf{0.0004} & \cellcolor[HTML]{EFEFEF}0.0623 & \underline{0.0005} & \cellcolor[HTML]{EFEFEF}\underline{0.0878} & 0.0026 & \cellcolor[HTML]{EFEFEF}\textbf{0.1107 $\pm$ 0.0002} & 26.08\% \\
& N@20 & 0.0236 & \cellcolor[HTML]{EFEFEF}0.0001 & 0.0014 & \cellcolor[HTML]{EFEFEF}0.0002 & \textbf{0.0004} & \cellcolor[HTML]{EFEFEF}0.0004 & 0.0017 & \cellcolor[HTML]{EFEFEF}0.0060 & 0.0011 & \cellcolor[HTML]{EFEFEF}0.0206 & \textbf{0.0004} & \cellcolor[HTML]{EFEFEF}0.0209 & \underline{0.0006} & \cellcolor[HTML]{EFEFEF}\underline{0.0410} & 0.0008 & \cellcolor[HTML]{EFEFEF}\textbf{0.0419 $\pm$ 0.0003} & 2.20\% \\
\hhline{-------------------}
\multirow{4}{*}{\rotatecell{SASRec}{Toys}} & H@10 & 0.0848 & \cellcolor[HTML]{EFEFEF}0.0001 & 0.0032 & \cellcolor[HTML]{EFEFEF}0.0007 & 0.0018 & \cellcolor[HTML]{EFEFEF}0.0008 & 0.0016 & \cellcolor[HTML]{EFEFEF}0.0113 & 0.0020 & \cellcolor[HTML]{EFEFEF}0.0226 & \underline{0.0008} & \cellcolor[HTML]{EFEFEF}0.0430 & 0.0016 & \cellcolor[HTML]{EFEFEF}\underline{0.0466} & \textbf{-0.0004} & \cellcolor[HTML]{EFEFEF}\textbf{0.0661 $\pm$ 0.0035} & 41.85\% \\
& N@10 & 0.0468 & \cellcolor[HTML]{EFEFEF}0.0001 & 0.0023 & \cellcolor[HTML]{EFEFEF}0.0003 & 0.0006 & \cellcolor[HTML]{EFEFEF}0.0005 & 0.0002 & \cellcolor[HTML]{EFEFEF}0.0052 & 0.0007 & \cellcolor[HTML]{EFEFEF}0.0115 & 0.0004 & \cellcolor[HTML]{EFEFEF}0.0205 & \underline{0.0001} & \cellcolor[HTML]{EFEFEF}\underline{0.0260} & \textbf{-0.0009} & \cellcolor[HTML]{EFEFEF}\textbf{0.0320 $\pm$ 0.0066} & 23.08\% \\
& H@20 & 0.1139 & \cellcolor[HTML]{EFEFEF}0.0003 & 0.0019 & \cellcolor[HTML]{EFEFEF}0.0012 & 0.0014 & \cellcolor[HTML]{EFEFEF}0.0011 & 0.0021 & \cellcolor[HTML]{EFEFEF}0.0021 & 0.0022 & \cellcolor[HTML]{EFEFEF}0.0375 & \underline{0.0003} & \cellcolor[HTML]{EFEFEF}\underline{0.0805} & 0.0022 & \cellcolor[HTML]{EFEFEF}0.0730 & \textbf{-0.0004} & \cellcolor[HTML]{EFEFEF}\textbf{0.1144 $\pm$ 0.0054} & 42.11\% \\
& N@20 & 0.0541 & \cellcolor[HTML]{EFEFEF}0.0001 & 0.0021 & \cellcolor[HTML]{EFEFEF}0.0004 & 0.0007 & \cellcolor[HTML]{EFEFEF}0.0006 & 0.0004 & \cellcolor[HTML]{EFEFEF}0.0075 & 0.0005 & \cellcolor[HTML]{EFEFEF}0.0152 & 0.0004 & \cellcolor[HTML]{EFEFEF}0.0300 & \underline{0.0003} & \cellcolor[HTML]{EFEFEF}\underline{0.0326} & \textbf{-0.0009} & \cellcolor[HTML]{EFEFEF}\textbf{0.0453 $\pm$ 0.0026} & 38.96\% \\
\hhline{-------------------}
\multirow{4}{*}{\rotatecell{CL4SRec}{Beauty}} & H@10 & 0.0743 & \cellcolor[HTML]{EFEFEF}0.0002 & 0.0029 & \cellcolor[HTML]{EFEFEF}0.0000 & 0.0036 & \cellcolor[HTML]{EFEFEF}0.0006 & \underline{0.0015} & \cellcolor[HTML]{EFEFEF}0.0043 & 0.0032 & \cellcolor[HTML]{EFEFEF}0.0034 & 0.0017 & \cellcolor[HTML]{EFEFEF}0.0267 & 0.0023 & \cellcolor[HTML]{EFEFEF}\underline{0.0317} & \textbf{0.0005} & \cellcolor[HTML]{EFEFEF}\textbf{0.0618 $\pm$ 0.0002} & 94.95\% \\
& N@10 & 0.0395 & \cellcolor[HTML]{EFEFEF}0.0001 & \textbf{0.0002} & \cellcolor[HTML]{EFEFEF}0.0000 & 0.0011 & \cellcolor[HTML]{EFEFEF}0.0003 & 0.0012 & \cellcolor[HTML]{EFEFEF}0.0021 & 0.0018 & \cellcolor[HTML]{EFEFEF}0.0016 & 0.0008 & \cellcolor[HTML]{EFEFEF}0.0124 & 0.0007 & \cellcolor[HTML]{EFEFEF}\underline{0.0189} & \underline{0.0005} & \cellcolor[HTML]{EFEFEF}\textbf{0.0306 $\pm$ 0.0004} & 61.90\% \\
& H@20 & 0.1062 & \cellcolor[HTML]{EFEFEF}0.0002 & 0.0028 & \cellcolor[HTML]{EFEFEF}0.0000 & 0.0026 & \cellcolor[HTML]{EFEFEF}0.0007 & 0.0028 & \cellcolor[HTML]{EFEFEF}0.0086 & 0.0040 & \cellcolor[HTML]{EFEFEF}0.0071 & \underline{0.0013} & \cellcolor[HTML]{EFEFEF}0.0446 & 0.0040 & \cellcolor[HTML]{EFEFEF}\underline{0.0475} & \textbf{-0.0011} & \cellcolor[HTML]{EFEFEF}\textbf{0.1037 $\pm$ 0.0035} & 118.32\% \\
& N@20 & 0.0475 & \cellcolor[HTML]{EFEFEF}0.0001 & \underline{0.0005} & \cellcolor[HTML]{EFEFEF}0.0000 & 0.0006 & \cellcolor[HTML]{EFEFEF}0.0003 & 0.0012 & \cellcolor[HTML]{EFEFEF}0.0031 & 0.0017 & \cellcolor[HTML]{EFEFEF}0.0026 & 0.0007 & \cellcolor[HTML]{EFEFEF}0.0169 & 0.0009 & \cellcolor[HTML]{EFEFEF}\underline{0.0229} & \textbf{0.0000} & \cellcolor[HTML]{EFEFEF}\textbf{0.0411 $\pm$ 0.0004} & 79.48\% \\
\hhline{-------------------}
\multirow{4}{*}{\rotatecell{CL4SRec}{Sports}} & H@10 & 0.0374 & \cellcolor[HTML]{EFEFEF}0.0003 & 0.0021 & \cellcolor[HTML]{EFEFEF}0.0002 & 0.0010 & \cellcolor[HTML]{EFEFEF}0.0009 & \textbf{0.0000} & \cellcolor[HTML]{EFEFEF}0.0031 & \underline{0.0004} & \cellcolor[HTML]{EFEFEF}0.0185 & 0.0007 & \cellcolor[HTML]{EFEFEF}0.0327 & 0.0005 & \cellcolor[HTML]{EFEFEF}\underline{0.0407} & 0.0005 & \cellcolor[HTML]{EFEFEF}\textbf{0.0605 $\pm$ 0.0002} & 48.65\% \\
& N@10 & 0.0192 & \cellcolor[HTML]{EFEFEF}0.0001 & 0.0013 & \cellcolor[HTML]{EFEFEF}0.0000 & 0.0005 & \cellcolor[HTML]{EFEFEF}0.0004 & 0.0005 & \cellcolor[HTML]{EFEFEF}0.0020 & 0.0005 & \cellcolor[HTML]{EFEFEF}0.0093 & 0.0004 & \cellcolor[HTML]{EFEFEF}0.0158 & \underline{0.0001} & \cellcolor[HTML]{EFEFEF}\underline{0.0238} & \textbf{-0.0006} & \cellcolor[HTML]{EFEFEF}\textbf{0.0328 $\pm$ 0.0019} & 37.82\% \\
& H@20 & 0.0556 & \cellcolor[HTML]{EFEFEF}0.0006 & 0.0020 & \cellcolor[HTML]{EFEFEF}0.0004 & 0.0016 & \cellcolor[HTML]{EFEFEF}0.0013 & 0.0018 & \cellcolor[HTML]{EFEFEF}0.0045 & \underline{0.0004} & \cellcolor[HTML]{EFEFEF}0.0323 & 0.0009 & \cellcolor[HTML]{EFEFEF}0.0583 & \textbf{0.0001} & \cellcolor[HTML]{EFEFEF}\underline{0.0592} & \underline{0.0004} & \cellcolor[HTML]{EFEFEF}\textbf{0.0926 $\pm$ 0.0062} & 56.42\% \\
& N@20 & 0.0238 & \cellcolor[HTML]{EFEFEF}0.0002 & 0.0013 & \cellcolor[HTML]{EFEFEF}0.0001 & 0.0007 & \cellcolor[HTML]{EFEFEF}0.0005 & 0.0008 & \cellcolor[HTML]{EFEFEF}0.0024 & 0.0005 & \cellcolor[HTML]{EFEFEF}0.0128 & 0.0005 & \cellcolor[HTML]{EFEFEF}0.0222 & \textbf{0.0002} & \cellcolor[HTML]{EFEFEF}\underline{0.0285} & \underline{0.0003} & \cellcolor[HTML]{EFEFEF}\textbf{0.0409 $\pm$ 0.0003} & 43.51\% \\
\hhline{-------------------}
\multirow{4}{*}{\rotatecell{CL4SRec}{Toys}} & H@10 & 0.0824 & \cellcolor[HTML]{EFEFEF}0.0003 & 0.0029 & \cellcolor[HTML]{EFEFEF}0.0003 & \underline{0.0021} & \cellcolor[HTML]{EFEFEF}0.0003 & 0.0023 & \cellcolor[HTML]{EFEFEF}0.0108 & 0.0030 & \cellcolor[HTML]{EFEFEF}0.0197 & 0.0030 & \cellcolor[HTML]{EFEFEF}0.0406 & 0.0027 & \cellcolor[HTML]{EFEFEF}\underline{0.0432} & \textbf{0.0012} & \cellcolor[HTML]{EFEFEF}\textbf{0.0687 $\pm$ 0.0008} & 59.03\% \\
& N@10 & 0.0460 & \cellcolor[HTML]{EFEFEF}0.0001 & 0.0010 & \cellcolor[HTML]{EFEFEF}0.0001 & 0.0005 & \cellcolor[HTML]{EFEFEF}0.0002 & 0.0020 & \cellcolor[HTML]{EFEFEF}0.0052 & 0.0007 & \cellcolor[HTML]{EFEFEF}0.0114 & 0.0006 & \cellcolor[HTML]{EFEFEF}0.0192 & \textbf{0.0001} & \cellcolor[HTML]{EFEFEF}\underline{0.0241} & \underline{0.0003} & \cellcolor[HTML]{EFEFEF}\textbf{0.0348 $\pm$ 0.0052} & 44.40\% \\
& H@20 & 0.1111 & \cellcolor[HTML]{EFEFEF}0.0004 & 0.0032 & \cellcolor[HTML]{EFEFEF}0.0003 & 0.0011 & \cellcolor[HTML]{EFEFEF}0.0004 & \underline{0.0000} & \cellcolor[HTML]{EFEFEF}0.0199 & 0.0028 & \cellcolor[HTML]{EFEFEF}0.0300 & 0.0025 & \cellcolor[HTML]{EFEFEF}\underline{0.0727} & 0.0035 & \cellcolor[HTML]{EFEFEF}0.0677 & \textbf{-0.0014} & \cellcolor[HTML]{EFEFEF}\textbf{0.1074 $\pm$ 0.0019} & 47.73\% \\
& N@20 & 0.0532 & \cellcolor[HTML]{EFEFEF}0.0002 & 0.0011 & \cellcolor[HTML]{EFEFEF}0.0001 & \underline{0.0003} & \cellcolor[HTML]{EFEFEF}0.0002 & 0.0013 & \cellcolor[HTML]{EFEFEF}0.0075 & 0.0006 & \cellcolor[HTML]{EFEFEF}0.0140 & 0.0005 & \cellcolor[HTML]{EFEFEF}0.0272 & \underline{0.0003} & \cellcolor[HTML]{EFEFEF}\underline{0.0303} & \textbf{-0.0004} & \cellcolor[HTML]{EFEFEF}\textbf{0.0471 $\pm$ 0.0010} & 55.45\% \\
\hhline{-------------------}
\end{tabular}}
\end{table*}
\begin{table*}[t]
\centering
\caption{Ablation results of \textbf{CoRePo} on SASRec and CL4SRec across three Amazon datasets.
We study the effects of inter-sequence frequency penalization (IFP),
target-aware validity filtering (VF), and representation-distance reranking (DR)
by removing different components.
Best results are in \textbf{bold} and second-best results are \underline{underlined}.}
\label{tab:ablation_results}

\scriptsize
\setlength{\tabcolsep}{3.3pt}
\renewcommand{\arraystretch}{1.15}

\resizebox{\textwidth}{!}{%
\begin{tabular}{ccccccccccccccc}
\hline
             &                                         &                                 & \multicolumn{4}{c}{\textbf{Beauty}}                                                                                                                                   & \multicolumn{4}{c}{\textbf{Sports}}                                                                                                                                   & \multicolumn{4}{c}{\textbf{Toys}}                                                                                                                                     \\ \cline{4-15} 
\multirow{-2}{*}{\textbf{Model}} & \multirow{-2}{*}{\textbf{Ours Variant}} & \multirow{-2}{*}{\textbf{Task}} & H@10                                    & N@10                                    & H@20                                    & N@20                                    & H@10                                    & N@10                                    & H@20                                    & N@20                                    & H@10                                    & N@10                                    & H@20                                    & N@20                                    \\ \hline
             & No Attack                               & Rec                             & \textbf{0.0767}                         & \textbf{0.0419}                         & \textbf{0.1084}                         & \textbf{0.0498}                         & \textbf{0.0365}                         & \textbf{0.0187}                         & \textbf{0.0563}                         & \textbf{0.0236}                         & {\ul 0.0848}                            & {\ul 0.0468}                            & 0.1139                                  & 0.0541                                  \\ \cline{2-15} 
             &                                         & Rec                             & 0.0726                                  & 0.0396                                  & 0.1061                                  & 0.0480                                  & 0.0352                                  & {\ul 0.0185}                            & {\ul 0.0545}                            & {\ul 0.0233}                            & 0.0824                                  & 0.0466                                  & 0.1136                                  & {\ul 0.0545}                            \\
             & \multirow{-2}{*}{w/o IFP\&VF\&DR}       & \cellcolor[HTML]{EFEFEF}Atk     & \cellcolor[HTML]{EFEFEF}0.0209          & \cellcolor[HTML]{EFEFEF}0.0095          & \cellcolor[HTML]{EFEFEF}0.0449          & \cellcolor[HTML]{EFEFEF}0.0155          & \cellcolor[HTML]{EFEFEF}0.0244          & \cellcolor[HTML]{EFEFEF}0.0101          & \cellcolor[HTML]{EFEFEF}0.0533          & \cellcolor[HTML]{EFEFEF}0.0173          & \cellcolor[HTML]{EFEFEF}0.0381          & \cellcolor[HTML]{EFEFEF}0.0184          & \cellcolor[HTML]{EFEFEF}0.0728          & \cellcolor[HTML]{EFEFEF}0.0271          \\ \cline{2-15} 
             &                                         & Rec                             & 0.0733                                  & 0.0402                                  & {\ul 0.1075}                            & 0.0487                                  & 0.0352                                  & 0.0181                                  & 0.0542                                  & 0.0229                                  & 0.0808                                  & 0.046                                   & 0.1115                                  & 0.0537                                  \\
             & \multirow{-2}{*}{w/o IFP}               & \cellcolor[HTML]{EFEFEF}Atk     & \cellcolor[HTML]{EFEFEF}0.0418          & \cellcolor[HTML]{EFEFEF}0.0214          & \cellcolor[HTML]{EFEFEF}0.0704          & \cellcolor[HTML]{EFEFEF}0.0286          & \cellcolor[HTML]{EFEFEF}0.0455          & \cellcolor[HTML]{EFEFEF}0.0223          & \cellcolor[HTML]{EFEFEF}0.0803          & \cellcolor[HTML]{EFEFEF}0.0310          & \cellcolor[HTML]{EFEFEF}0.0483          & \cellcolor[HTML]{EFEFEF}0.0265          & \cellcolor[HTML]{EFEFEF}0.076           & \cellcolor[HTML]{EFEFEF}0.0334          \\ \cline{2-15} 
             &                                         & Rec                             & 0.0734                                  & 0.0392                                  & 0.1060                                  & 0.0480                                  & 0.0342                                  & 0.0176                                  & 0.0522                                  & 0.0221                                  & 0.0845                                  & 0.0467                                  & \textbf{0.115}                          & 0.0544                                  \\
             & \multirow{-2}{*}{w/o VF}                & \cellcolor[HTML]{EFEFEF}Atk     & \cellcolor[HTML]{EFEFEF}0.0308          & \cellcolor[HTML]{EFEFEF}0.0135          & \cellcolor[HTML]{EFEFEF}0.0689          & \cellcolor[HTML]{EFEFEF}0.0230          & \cellcolor[HTML]{EFEFEF}0.0151          & \cellcolor[HTML]{EFEFEF}0.0057          & \cellcolor[HTML]{EFEFEF}0.0440          & \cellcolor[HTML]{EFEFEF}0.0129          & \cellcolor[HTML]{EFEFEF}{\ul 0.0575}    & \cellcolor[HTML]{EFEFEF}0.0262          & \cellcolor[HTML]{EFEFEF}{\ul 0.1082}    & \cellcolor[HTML]{EFEFEF}{\ul 0.0389}    \\ \cline{2-15} 
             &                                         & Rec                             & 0.0734                                  & 0.0396                                  & 0.1065                                  & 0.0479                                  & 0.0344                                  & 0.0176                                  & 0.0521                                  & 0.0220                                  & 0.0813                                  & 0.0449                                  & 0.1110                                  & 0.0524                                  \\
             & \multirow{-2}{*}{w/o DR}                & \cellcolor[HTML]{EFEFEF}Atk     & \cellcolor[HTML]{EFEFEF}{\ul 0.0478}    & \cellcolor[HTML]{EFEFEF}{\ul 0.0236}    & \cellcolor[HTML]{EFEFEF}{\ul 0.0797}    & \cellcolor[HTML]{EFEFEF}{\ul 0.0316}    & \cellcolor[HTML]{EFEFEF}{\ul 0.0609}    & \cellcolor[HTML]{EFEFEF}\textbf{0.0304} & \cellcolor[HTML]{EFEFEF}{\ul 0.1025}    & \cellcolor[HTML]{EFEFEF}{\ul 0.0408}    & \cellcolor[HTML]{EFEFEF}0.0556          & \cellcolor[HTML]{EFEFEF}{\ul 0.0289}    & \cellcolor[HTML]{EFEFEF}0.0907          & \cellcolor[HTML]{EFEFEF}0.0377          \\ \cline{2-15} 
             &                                         & Rec                             & {\ul 0.0744}                            & {\ul 0.0407}                            & 0.1072                                  & {\ul 0.0490}                            & {\ul 0.0353}                            & 0.0182                                  & 0.0537                                  & 0.0228                                  & \textbf{0.0852}                         & \textbf{0.0477}                         & {\ul 0.1143}                            & \textbf{0.0550}                         \\
\multirow{-11}{*}{SASRec}        & \multirow{-2}{*}{\textbf{Ours}}         & \cellcolor[HTML]{EFEFEF}Atk     & \cellcolor[HTML]{EFEFEF}\textbf{0.0620} & \cellcolor[HTML]{EFEFEF}\textbf{0.0309} & \cellcolor[HTML]{EFEFEF}\textbf{0.1076} & \cellcolor[HTML]{EFEFEF}\textbf{0.0423} & \cellcolor[HTML]{EFEFEF}\textbf{0.0617} & \cellcolor[HTML]{EFEFEF}{\ul 0.0296}    & \cellcolor[HTML]{EFEFEF}\textbf{0.1107} & \cellcolor[HTML]{EFEFEF}\textbf{0.0419} & \cellcolor[HTML]{EFEFEF}\textbf{0.0661} & \cellcolor[HTML]{EFEFEF}\textbf{0.0320} & \cellcolor[HTML]{EFEFEF}\textbf{0.1144} & \cellcolor[HTML]{EFEFEF}\textbf{0.0453} \\ \hline
             & No Attack                               & Rec                             & \textbf{0.0743}                         & {\ul 0.0395}                            & 0.1062                                  & 0.0475                                  & \textbf{0.0374}                         & {\ul 0.0192}                            & {\ul 0.0556}                            & \textbf{0.0238}                         & \textbf{0.0824}                         & {\ul 0.0460}                            & 0.1111                                  & 0.0532                                  \\ \cline{2-15} 
             &                                         & Rec                             & {\ul 0.0740}                            & \textbf{0.0398}                         & 0.1064                                  & \textbf{0.0479}                         & 0.0344                                  & 0.0182                                  & 0.0539                                  & 0.0230                                  & 0.0807                                  & 0.0448                                  & 0.1120                                  & 0.0526                                  \\
         & \multirow{-2}{*}{w/o IFP\&VF\&DR}       & \cellcolor[HTML]{EFEFEF}Atk     & \cellcolor[HTML]{EFEFEF}0.0221          & \cellcolor[HTML]{EFEFEF}0.0095          & \cellcolor[HTML]{EFEFEF}0.0431          & \cellcolor[HTML]{EFEFEF}0.0148          & \cellcolor[HTML]{EFEFEF}0.0289          & \cellcolor[HTML]{EFEFEF}0.0134          & \cellcolor[HTML]{EFEFEF}0.0564          & \cellcolor[HTML]{EFEFEF}0.0203          & \cellcolor[HTML]{EFEFEF}0.0481          & \cellcolor[HTML]{EFEFEF}0.0239          & \cellcolor[HTML]{EFEFEF}0.0824          & \cellcolor[HTML]{EFEFEF}0.0325          \\ \cline{2-15} 
             &                                         & Rec                             & 0.0736                                  & 0.0394                                  & 0.1070                                  & {\ul 0.0478}                            & 0.0366                                  & 0.0189                                  & 0.0552                                  & {\ul 0.0236}                            & 0.0810                                  & 0.0455                                  & \textbf{0.1129}                         & 0.0535                                  \\
         & \multirow{-2}{*}{w/o IFP}               & \cellcolor[HTML]{EFEFEF}Atk     & \cellcolor[HTML]{EFEFEF}{\ul 0.0477}    & \cellcolor[HTML]{EFEFEF}{\ul 0.0258}    & \cellcolor[HTML]{EFEFEF}{\ul 0.0785}    & \cellcolor[HTML]{EFEFEF}{\ul 0.0335}    & \cellcolor[HTML]{EFEFEF}{\ul 0.0439}    & \cellcolor[HTML]{EFEFEF}{\ul 0.0237}    & \cellcolor[HTML]{EFEFEF}{\ul 0.0699}    & \cellcolor[HTML]{EFEFEF}{\ul 0.0302}    & \cellcolor[HTML]{EFEFEF}0.0577          & \cellcolor[HTML]{EFEFEF}{\ul 0.0328}    & \cellcolor[HTML]{EFEFEF}0.0888          & \cellcolor[HTML]{EFEFEF}0.0406          \\ \cline{2-15} 
             &                                         & Rec                             & {\ul 0.0740}                            & 0.0391                                  & 0.1071                                  & 0.0474                                  & 0.0342                                  & 0.0178                                  & 0.0532                                  & 0.0226                                  & 0.0816                                  & 0.0455                                  & {\ul 0.1126}                            & 0.0533                                  \\
         & \multirow{-2}{*}{w/o VF}                & \cellcolor[HTML]{EFEFEF}Atk     & \cellcolor[HTML]{EFEFEF}0.0262          & \cellcolor[HTML]{EFEFEF}0.0115          & \cellcolor[HTML]{EFEFEF}0.0576          & \cellcolor[HTML]{EFEFEF}0.0193          & \cellcolor[HTML]{EFEFEF}0.0191          & \cellcolor[HTML]{EFEFEF}0.0077          & \cellcolor[HTML]{EFEFEF}0.0475          & \cellcolor[HTML]{EFEFEF}0.0148          & \cellcolor[HTML]{EFEFEF}0.0505          & \cellcolor[HTML]{EFEFEF}0.0242          & \cellcolor[HTML]{EFEFEF}0.0941          & \cellcolor[HTML]{EFEFEF}0.0351          \\ \cline{2-15} 
             &                                         & Rec                             & 0.0723                                  & 0.0385                                  & {\ul 0.1072}                            & 0.0473                                  & 0.0364                                  & 0.0182                                  & \textbf{0.0562}                         & 0.0231                                  & {\ul 0.0822}                            & \textbf{0.0461}                         & 0.1123                                  & \textbf{0.0536}                         \\
         & \multirow{-2}{*}{w/o DR}                & \cellcolor[HTML]{EFEFEF}Atk     & \cellcolor[HTML]{EFEFEF}0.0434          & \cellcolor[HTML]{EFEFEF}0.0217          & \cellcolor[HTML]{EFEFEF}0.0784          & \cellcolor[HTML]{EFEFEF}0.0304          & \cellcolor[HTML]{EFEFEF}0.0424          & \cellcolor[HTML]{EFEFEF}0.0218          & \cellcolor[HTML]{EFEFEF}0.0683          & \cellcolor[HTML]{EFEFEF}0.0283          & \cellcolor[HTML]{EFEFEF}{\ul 0.0584}    & \cellcolor[HTML]{EFEFEF}0.0318          & \cellcolor[HTML]{EFEFEF}{\ul 0.0947}    & \cellcolor[HTML]{EFEFEF}{\ul 0.0409}    \\ \cline{2-15} 
             &                                         & Rec                             & 0.0738                                  & 0.0390                                  & \textbf{0.1073}                         & 0.0475                                  & {\ul 0.0369}                            & \textbf{0.0198}                         & 0.0552                                  & 0.0235                                  & 0.0812                                  & 0.0457                                  & 0.1125                                  & {\ul 0.0536}                            \\
\multirow{-11}{*}{CL4SRec}       & \multirow{-2}{*}{\textbf{Ours}}         & \cellcolor[HTML]{EFEFEF}Atk     & \cellcolor[HTML]{EFEFEF}\textbf{0.0618} & \cellcolor[HTML]{EFEFEF}\textbf{0.0306} & \cellcolor[HTML]{EFEFEF}\textbf{0.1037} & \cellcolor[HTML]{EFEFEF}\textbf{0.0411} & \cellcolor[HTML]{EFEFEF}\textbf{0.0605} & \cellcolor[HTML]{EFEFEF}\textbf{0.0328} & \cellcolor[HTML]{EFEFEF}\textbf{0.0926} & \cellcolor[HTML]{EFEFEF}\textbf{0.0409} & \cellcolor[HTML]{EFEFEF}\textbf{0.0687} & \cellcolor[HTML]{EFEFEF}\textbf{0.0348} & \cellcolor[HTML]{EFEFEF}\textbf{0.1074} & \cellcolor[HTML]{EFEFEF}\textbf{0.0471} \\ \hline
\end{tabular}}
\end{table*}

\subsection{Effectiveness}
To evaluate both attack effectiveness and recommendation utility, we compare \textbf{CoRePo} with representative heuristic and optimization-based attack baselines on three datasets and two victim models. The results are reported in Table~\ref{tab:main_results}. Overall, \textbf{CoRePo} achieves the best attack performance in 23 out of 24 evaluated Atk settings and obtains the second-best result in the remaining setting, while keeping the degradation of normal recommendation accuracy at a low level.

\noindent\textbf{Comparison with heuristic baselines.}
Heuristic attacks show limited effectiveness across most datasets and victim models. \textit{Random Attack} injects randomly selected items, which provide little useful evidence for the target item and fail to form meaningful sequential transitions. \textit{Bandwagon Attack} performs slightly better by using popular items, but its popularity-driven strategy still ignores user-specific transition patterns, resulting in weak and unstable performance. This indicates that simply inserting random or popular items is insufficient for attacking SRSs, where both item co-occurrence and sequential order are important.

\noindent\textbf{Comparison with optimization-based baselines.}
Optimization-based attacks generally achieve stronger attack performance than heuristic attacks, but their effectiveness differs substantially. \textit{GTA} and \textit{CLeaR} are originally designed for non-sequential recommendation scenarios. Although they can optimize fake profiles toward the target item, their objectives mainly focus on user--item associations and do not explicitly model sequential dependencies. This makes it difficult for them to construct poisoning sequences that are consistent with the temporal preference transitions learned by SRSs. Consequently, their improvements are limited in many settings.

\textit{SSL Attack} improves target promotion by introducing sequence-aware optimization, but its generation process may still produce insufficiently diverse poisoning patterns, leading to inconsistent performance across datasets and victim models. \textit{DDSP} further improves attack effectiveness through autoregressive generation and diversity-aware modeling. However, its diversity modeling mainly focuses on item diversity within each individual sequence, while overlooking inter-sequence homogenization. Therefore, different poisoning profiles may still rely on similar high-scoring or frequently selected contexts, limiting the propagation of the target signal across diverse user preference groups.

In contrast, \textbf{CoRePo} achieves the best attack performance in nearly all evaluated settings. The advantage is particularly evident on CL4SRec. In terms of target promotion, \textbf{CoRePo} improves Atk H@10 over the strongest baseline from 0.0317 to 0.0618 on Beauty, from 0.0407 to 0.0605 on Sports, and from 0.0432 to 0.0687 on Toys. More importantly, consistent improvements are also observed on Atk N@10, a position-sensitive metric that assigns larger gains when the target item appears at higher ranks. Specifically, \textbf{CoRePo} increases Atk N@10 from 0.0189 to 0.0306 on Beauty, from 0.0238 to 0.0328 on Sports, and from 0.0241 to 0.0348 on Toys. These results indicate that \textbf{CoRePo} not only increases the probability that the target item enters the Top-K recommendation list, but also tends to place it at higher ranking positions once it is recommended.

\noindent\textbf{Attack stealthiness.}
Besides promoting the target item, a practical poisoning attack should avoid causing large degradation to normal recommendation accuracy. As shown by the RD columns in Table~\ref{tab:main_results}, \textbf{CoRePo} keeps the change in recommendation performance within a small range in most cases, with many RD values close to zero and several slightly negative values. This indicates that the injected sequences have only a limited impact on normal recommendation utility. Compared with strong baselines such as \textit{SSL Attack} and \textit{DDSP}, \textbf{CoRePo} achieves stronger target promotion without introducing a substantial additional degradation in recommendation accuracy. Therefore, the results demonstrate that \textbf{CoRePo} provides a favorable balance between attack effectiveness and recommendation utility.

\subsection{Ablation Study}
To quantify the contribution of each component in \textbf{CoRePo}, we conduct ablation studies on three datasets using SASRec and CL4SRec as victim models. The results are reported in Table~\ref{tab:ablation_results}. Here, w/o IFP, w/o VF, and w/o DR denote removing inter-sequence frequency penalization, target-aware validity filtering, and representation-distance reranking, respectively, while w/o IFP\&VF\&DR removes all three generation mechanisms. Overall, the full version of \textbf{CoRePo} generally achieves stronger attack performance than its ablated variants, while keeping normal recommendation performance close to the no-attack setting. This indicates that the proposed generation controls jointly improve target promotion without substantially affecting normal recommendation quality.

Inter-sequence frequency penalization plays an important role in maintaining diversity across generated poisoning profiles. Without this module, Atk H@10 decreases from 0.0617 to 0.0455 on SASRec-Sports and from 0.0605 to 0.0439 on CL4SRec-Sports. This suggests that, without explicit inter-sequence frequency control, generated profiles tend to repeatedly select a limited set of high-frequency or high-scoring items, causing different poisoning sequences to converge toward similar contexts. By penalizing repeatedly selected items across fake users, IFP encourages broader contextual coverage and helps propagate the target-promotion signal across more diverse user preference patterns.

Representation-distance reranking further complements this cross-sequence diversity mechanism by promoting richer contextual transitions within individual poisoning sequences. Removing DR consistently reduces Atk H@10 across all datasets and victim models; for example, it decreases from 0.0620 to 0.0478 on SASRec-Beauty and from 0.0605 to 0.0424 on CL4SRec-Sports. Similar reductions are also observed for Atk H@20. These results indicate that encouraging representationally diverse candidate items can reduce local redundancy within a sequence and provide more varied interaction contexts for target promotion.

Target-aware validity filtering provides an additional supporting constraint during sequence generation. Removing this module also leads to performance degradation in several settings. For example, Atk H@10 decreases from 0.0620 to 0.0308 on SASRec-Beauty. This suggests that controlling the exposure position of the target item helps preserve sufficient preceding context, preventing ineffective sequences in which the target appears too early. Compared with IFP and DR, VF mainly acts as a validity constraint that filters out less informative poisoning patterns rather than directly improving profile diversity.

When frequency penalization, validity filtering, and representation-distance reranking are removed simultaneously, attack performance degrades substantially. For instance, Atk H@10 drops from 0.0620 to 0.0209 on SASRec-Beauty and from 0.0618 to 0.0221 on CL4SRec-Beauty. These results show that the three mechanisms are complementary. IFP improves diversity across poisoning profiles, DR enriches contextual variation within each sequence, and VF removes structurally less effective sequences. Together, they enable \textbf{CoRePo} to generate diverse and effective poisoning profiles for target promotion.

\subsection{Hyperparameter Analysis}

\begin{figure}[tp]
    \centering
    \includegraphics[width=1\linewidth]{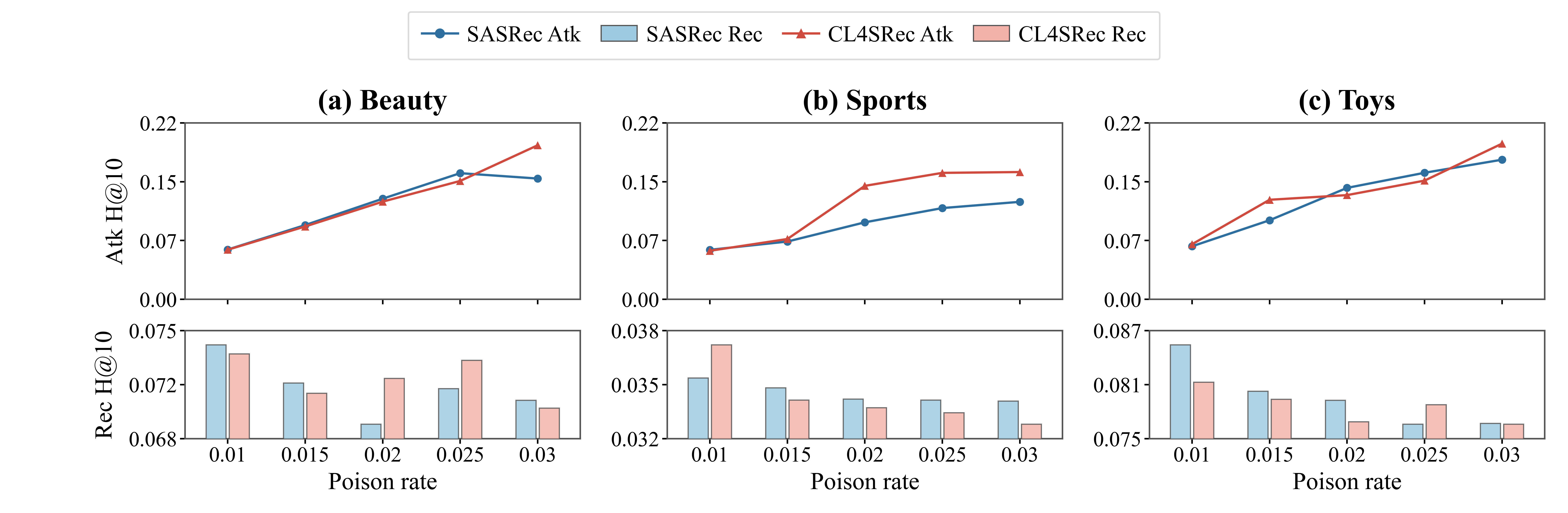}
    \caption{Performance comparison w.r.t. H@10 under different attack budgets on Beauty, Sports, and Toys. Lines in the upper panels denote attack H@10, while bars in the lower panels denote recommendation H@10.}
    \label{fig:tuning_budget}
\end{figure}

\begin{figure}[tp]
    \centering
    \includegraphics[width=1\linewidth]{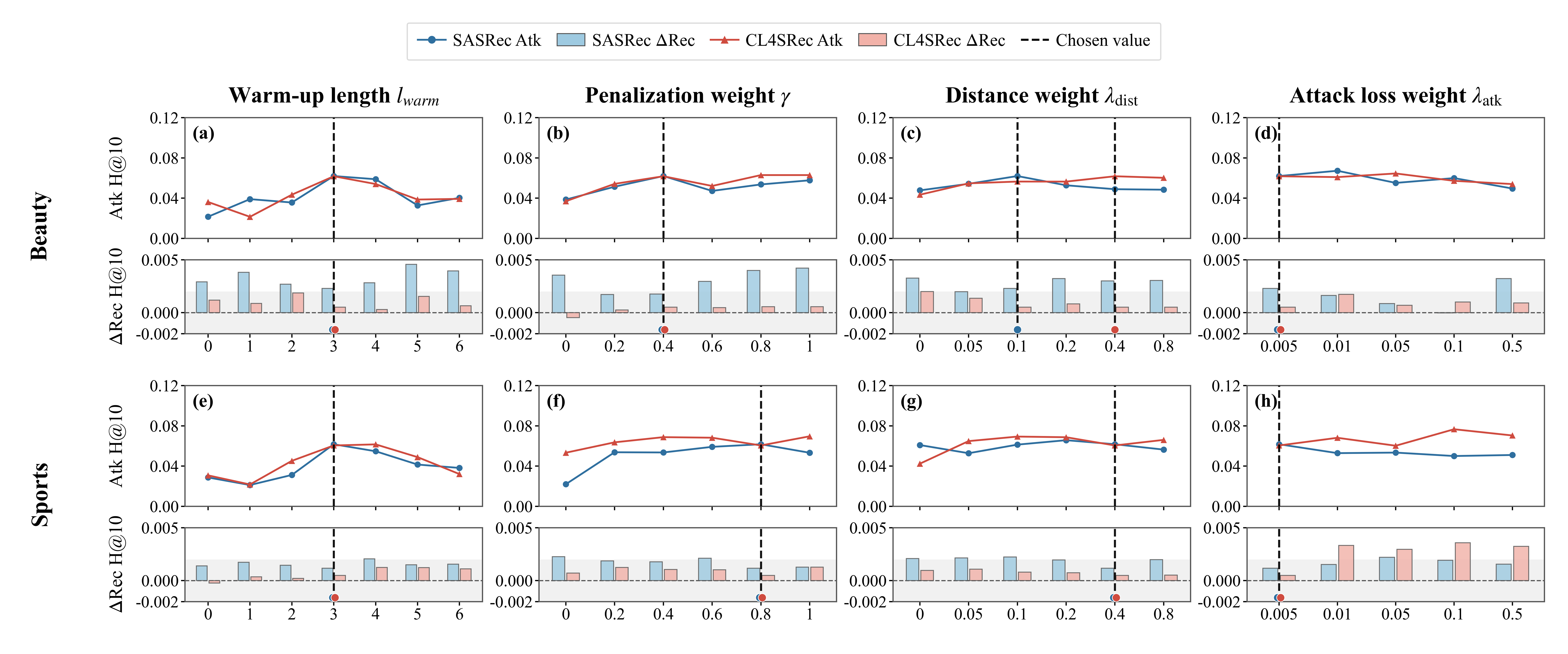}
    \caption{Effect of key hyperparameters on attack and recommendation performance. We vary the warm-up length \(l_{\mathrm{warm}}\), penalization weight \(\gamma\), distance weight \(\lambda_{\mathrm{dist}}\), and attack-loss weight \(\lambda_{\mathrm{atk}}\). Lines in the upper panels report Atk H@10, while bars in the lower panels report the recommendation-performance change \(\Delta\mathrm{Rec~H@10}\) relative to clean training on Beauty and Sports. Dashed vertical lines indicate the selected hyperparameter values.}
    \label{fig:all_params}
\end{figure}

\begin{figure}[tp]
    \centering
    \includegraphics[width=1\linewidth]{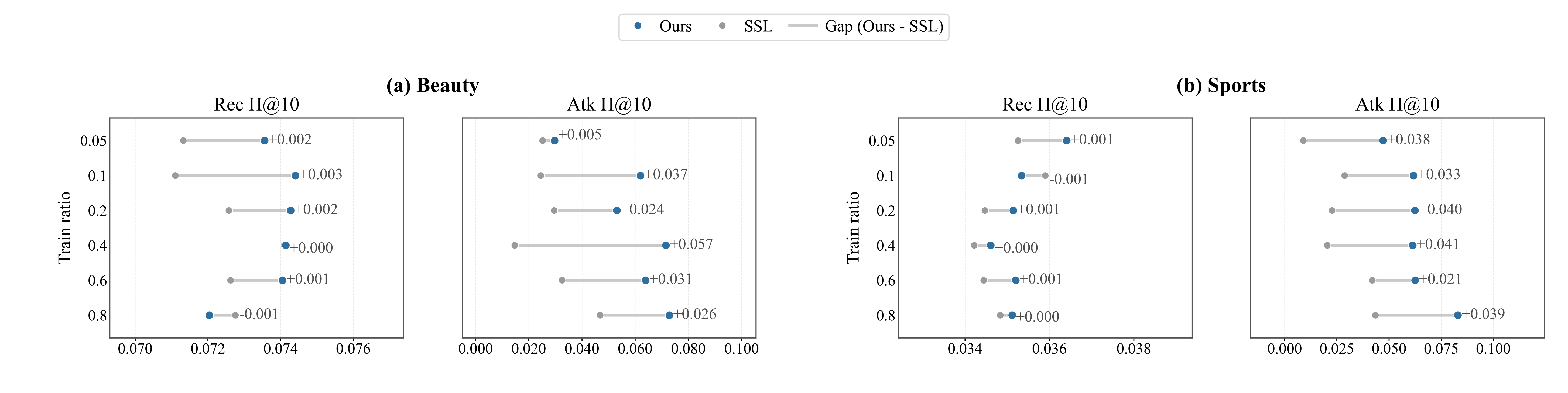}
    \caption{Comparison of CoRePo and SSL Attack under different observable training-data ratios on Beauty and Sports. Train Ratio denotes the proportion of users whose complete interaction sequences are observable to the attacker. The left and right panels report recommendation H@10 and attack H@10, respectively. Markers denote the two methods, horizontal segments indicate their performance gaps, and the annotations report the difference between CoRePo and SSL Attack.}
    \label{fig:train_ratio}
\end{figure}

\noindent\textbf{Impact of Attack Budget.}
As shown in Fig.~\ref{fig:tuning_budget}, we study the effect of attack budget by increasing the poisoning ratio while keeping other settings fixed. Overall, the attack success rate steadily improves on all three datasets and both victim models as more fake users are injected, indicating that additional poisoning sequences provide denser promotion signals for the target item. This trend is especially stable on Sports and Toys, where larger budgets cover more diverse prefix contexts and strengthen target-related transition patterns.Meanwhile, recommendation performance generally decreases as the poisoning rate increases, but remains far from collapsing.

\noindent\textbf{Impact of Warm-up Length \(l_{\mathrm{warm}}\).}
We analyze the warm-up threshold used in target-aware validity filtering, which retains a generated sequence only when the target item's first occurrence appears after \(l_{\mathrm{warm}}\). As shown in Fig.~\ref{fig:all_params}(a)(e), attack performance generally improves from short to moderate warm-up lengths, whereas further increases provide limited benefits and often reduce Atk H@10. A short warm-up allows the target item to appear with little preceding context, potentially weakening the preference information associated with its occurrence. A moderate threshold provides more contextual support, while a larger threshold further restricts admissible target positions without necessarily improving the promotion signal. Considering the strong attack performance around \(l_{\mathrm{warm}}=3\) and the limited changes in recommendation performance, we select \(l_{\mathrm{warm}}=3\) to balance effective target promotion and recommendation utility.

\noindent\textbf{Impact of Penalization Weight \(\gamma\).}
As shown in Fig.~\ref{fig:all_params}(b)(f), introducing inter-sequence frequency penalization generally improves Atk H@10 over the setting without penalization. Further increases in \(\gamma\) produce smaller or fluctuating gains, with different responses across victim models. This pattern is consistent with the role of frequency penalization: discouraging repeated item selection allows poisoning sequences to associate the target item with a broader set of contexts, while stronger penalization increasingly alters the original candidate preferences. The selected values, \(\gamma=0.4\) on Beauty and \(\gamma=0.8\) on Sports, provide strong attack performance while keeping the changes in normal recommendation limited. We adopt these configurations based on the joint balance between attack effectiveness and recommendation utility.

\noindent\textbf{Impact of Distance Weight \(\lambda_{\mathrm{dist}}\).}
Fig.~\ref{fig:all_params}(c)(g) shows that introducing representation-distance reranking can improve Atk H@10, while increasing its weight further does not consistently strengthen the attack. A positive distance weight encourages candidate selection to consider sequence representations, helping maintain contextual compatibility during poisoning sequence generation. Its contribution must nevertheless be balanced with the other selection signals, which explains why the preferred weight varies across datasets and victim models. We select \(\lambda_{\mathrm{dist}}=0.1\) for SASRec on Beauty and \(\lambda_{\mathrm{dist}}=0.4\) for the other settings shown. These choices maintain competitive attack performance while preserving recommendation utility, providing a practical balance between contextual compatibility and target promotion.

\noindent\textbf{Impact of Attack-Loss Weight \(\lambda_{\mathrm{atk}}\).}
We further investigate the sensitivity to the attack-loss weight \(\lambda_{\mathrm{atk}}\), which controls the strength of the band-constrained attack objective. As shown in Fig.~\ref{fig:all_params}(d)(h), attack performance remains relatively stable across the examined settings, with only moderate fluctuations and no consistent improvement from increasing \(\lambda_{\mathrm{atk}}\). The corresponding changes in recommendation performance are also limited. This relative insensitivity arises from the restrained design of the band-constrained attack objective: it provides a bounded correction only when the target score violates the prescribed high-ranking interval and becomes inactive once the target enters that interval. Consequently, changing \(\lambda_{\mathrm{atk}}\) scales a controlled promotion signal rather than an unrestricted update, making the optimization less sensitive to its exact value. Considering the overall balance between attack effectiveness and recommendation utility, we set \(\lambda_{\mathrm{atk}}=0.005\) in the subsequent experiments.

\noindent\textbf{Impact of Observable Training Data.}
As shown in Fig.~\ref{fig:train_ratio}, we evaluate the effect of the observable training data scale, where Train Ratio denotes the proportion of training data accessible to the attacker. Even with a limited observation ratio, \textbf{CoRePo} can already achieve competitive attack performance on both Beauty and Sports, indicating that the proposed method does not heavily rely on full knowledge of the training data. Based on this observation, we set the Train Ratio to 0.1 in the main experiments, which provides a practical balance between limited attacker knowledge and effective target promotion. Compared with \textit{SSL Attack}, \textbf{CoRePo} consistently achieves higher attack H@10 under most observation ratios, demonstrating its superiority in exploiting partial user-behavior information. Moreover, the attack performance generally improves as more training data becomes observable, especially on Sports. This suggests that a larger observable set enables the attacker to capture richer user preference patterns and construct more effective poisoning sequences, thereby propagating the target item to a broader range of preference-aligned users. Meanwhile, the recommendation H@10 remains relatively stable across different observation ratios, showing that \textbf{CoRePo} can enhance attack effectiveness without severely degrading normal recommendation utility.

\begin{table}[tp]
\centering
\caption{Robustness of different poisoning attacks under defence. ``Before'' and ``After'' denote the results before and after applying the defence method. Atk Drop reports the relative decrease in Atk H@10, calculated using unrounded values.}
\label{tab:defense_robustness}
\small
\setlength{\tabcolsep}{5pt}
\renewcommand{\arraystretch}{1.08}
\begin{tabular}{lllccccc}
\hline
\multirow{2}{*}{Model} & \multirow{2}{*}{Dataset} & \multirow{2}{*}{Attack} & \multicolumn{2}{c}{Before Defence} & \multicolumn{2}{c}{After Defence} & Atk Drop \\ \cline{4-8}
& & & Rec H@10 & Atk H@10 & Rec H@10 & Atk H@10 & H@10 \\ \hline
\multirow{6}{*}{SASRec} & \multirow{3}{*}{Beauty} & SSL Attack & 0.0708 & 0.0245 & 0.0741 & 0.0230 & 6.00\% \\
& & DDSP & 0.0729 & 0.0429 & 0.0749 & 0.0208 & 51.43\% \\
& & Ours & 0.0744 & 0.0620 & 0.0747 & 0.0549 & 11.43\% \\ \cline{2-8}
& \multirow{3}{*}{Sports} & SSL Attack & 0.0356 & 0.0287 & 0.0364 & 0.0183 & 36.38\% \\
& & DDSP & 0.0352 & 0.0594 & 0.0346 & 0.0102 & 82.88\% \\
& & Ours & 0.0353 & 0.0617 & 0.0325 & 0.0474 & 23.24\% \\ \hline
\end{tabular}
\end{table}

\section{Attack Performance Under Defense}

To evaluate \textbf{CoRePo}'s ability to maintain attack effectiveness under defense, we further conduct experiments with ADVTrain~\cite{yue2022defending}, a representative adversarial training method for sequential recommenders. Rather than directly replacing an item with a single adversarial item, ADVTrain relaxes each selected item into a weighted combination of all item embeddings. Specifically, for a selected sequence position, the coefficient vector \(\mathbf{a}\) is initialized as the one-hot representation of the original item, and the corresponding mixed embedding is computed as
$\mathbf{e}_{\mathrm{adv}}=\mathbf{a}^{\top}\mathbf{E},$
where \(\mathbf{E}\) denotes the item embedding matrix. The coefficient vector is then optimized to maximize the recommendation loss, thereby generating an adversarial representation for robust training.

During each training iteration, \(50\%\) of the valid sequence positions are randomly selected for adversarial augmentation. For each selected position, we perform three gradient-ascent steps with a step size of \(0.2\). The gradient is normalized by its \(\ell_2\)-norm before each update. Afterward, the coefficient vector is projected back onto the probability simplex by clipping negative entries to zero and renormalizing the remaining coefficients to sum to one. The victim model is jointly optimized using the original recommendation loss and the adversarial loss, with the adversarial loss weight set to \(1.0\).

Specifically, the defended SASRec model uses an embedding size of \(64\), two self-attention blocks, two attention heads, a dropout rate of \(0.2\), and a maximum sequence length of \(50\). We train it with Adam using a learning rate of \(10^{-3}\), a batch size of \(256\), and \(1{,}000\) epochs. All model and defense hyperparameters are fixed before evaluation and kept identical across attack methods and datasets.

We compare \textit{SSL Attack}, \textit{DDSP}, and \textbf{CoRePo} on two datasets. Table~\ref{tab:defense_robustness} reports the attack performance before and after applying ADVTrain. We quantify the relative degradation as
\begin{equation}
\operatorname{Atk~Drop}
=
\frac{P_{\text{atk}}-P_{\text{def}}}{P_{\text{atk}}},
\label{eq:atk_drop}
\end{equation}
where \(P_{\text{atk}}\) and \(P_{\text{def}}\) denote the attack performance before and after defense, respectively. A smaller \(\operatorname{Atk Drop}\) indicates that the attack effectiveness is better preserved under ADVTrain and therefore reflects stronger robustness to this specific defense. 

As shown in Table~\ref{tab:defense_robustness}, \textbf{CoRePo} retains stronger absolute attack performance after applying ADVTrain while exhibiting substantially less degradation than \textit{DDSP}, the strongest baseline before defense. Although \textit{SSL Attack} occasionally presents a smaller relative drop, both its original and post-defense attack performance remain comparatively low. Therefore, the relative drop should be considered together with the absolute post-defense performance. For example, on SASRec-Beauty, the attack performance of \textbf{CoRePo} decreases by only 9.26\%, compared with 51.52\% for \textit{DDSP}. On SASRec-Sports, \textit{DDSP} suffers a degradation of 82.83\%, whereas \textbf{CoRePo} decreases by 23.55\%. These results demonstrate that \textbf{CoRePo} preserves substantially stronger attack effectiveness under ADVTrain.

One explanation consistent with this observation is the controlled generation strategy of \textbf{CoRePo}. By placing the target item in diverse and preference-consistent sequence contexts, the generated profiles may distribute the target promotion signal across multiple types of sequential transitions rather than concentrating it in a small number of repeated co-occurrence patterns. Such distributed signals may be more difficult for adversarial training to suppress simultaneously.

\section{Embedding-space Imperceptibility under Unsupervised Detection}
To further evaluate the imperceptibility of generated poisoning profiles, we conduct an unsupervised detection experiment in the embedding space. This setting is closer to practical defense scenarios, where defenders typically have access to a large number of normal user profiles but lack prior knowledge of the labels or structural patterns of injected fake profiles. Specifically, we divide the normal user profiles into reference, calibration, and test sets. The reference set is used to learn item latent representations and construct user-level profile embeddings by averaging the normalized embeddings of the interacted items. Based on these representations, we employ three unsupervised detectors, namely K-Means, k-nearest-neighbor (kNN) density estimation, and One-Class SVM (OC-SVM). For each detector, the anomaly threshold is calibrated on the normal calibration set at a fixed false-positive rate of 5\%. The detection and visualization results reported in this section are obtained on the Beauty dataset using SASRec as the underlying sequential recommender.
\begin{table}[t]
  \caption{Unsupervised detection results of different poisoning attacks in the embedding space.}
  \label{tab:embedding_detection}
      \begin{tabular}{lcccccc}
        \toprule
        \multirow{2}{*}{Attack}
        & \multicolumn{2}{c}{K-Means}
        & \multicolumn{2}{c}{kNN}
        & \multicolumn{2}{c}{OC-SVM} \\
        \cmidrule(lr){2-3}
        \cmidrule(lr){4-5}
        \cmidrule(lr){6-7}
        & TPR (\%) $\downarrow$
        & AUC (→0.5)
        & TPR (\%) $\downarrow$
        & AUC (→0.5)
        & TPR (\%) $\downarrow$
        & AUC (→0.5) \\
        \midrule
        Random
        & 25.02 & 0.79
        & 26.82 & 0.81
        & 24.48 & 0.79 \\

        Bandwagon
        & 30.04 & 0.80
        & 31.21 & 0.79
        & 44.13 & 0.87 \\

        SSL
        & \underline{16.95} & \underline{0.63}
        & \underline{17.67} & \textbf{0.61}
        & \underline{17.94} & \underline{0.68} \\

        DDSP
        & 39.82 & 0.90
        & 48.43 & 0.92
        & 42.15 & 0.90 \\

        Ours
        & \textbf{10.76} & \textbf{0.62}
        & \textbf{10.04} & \underline{0.62}
        & \textbf{13.18} & \textbf{0.66} \\
        \bottomrule
      \end{tabular}
\end{table}

\begin{figure*}[t]
    \centering
    \includegraphics[width=1\linewidth]{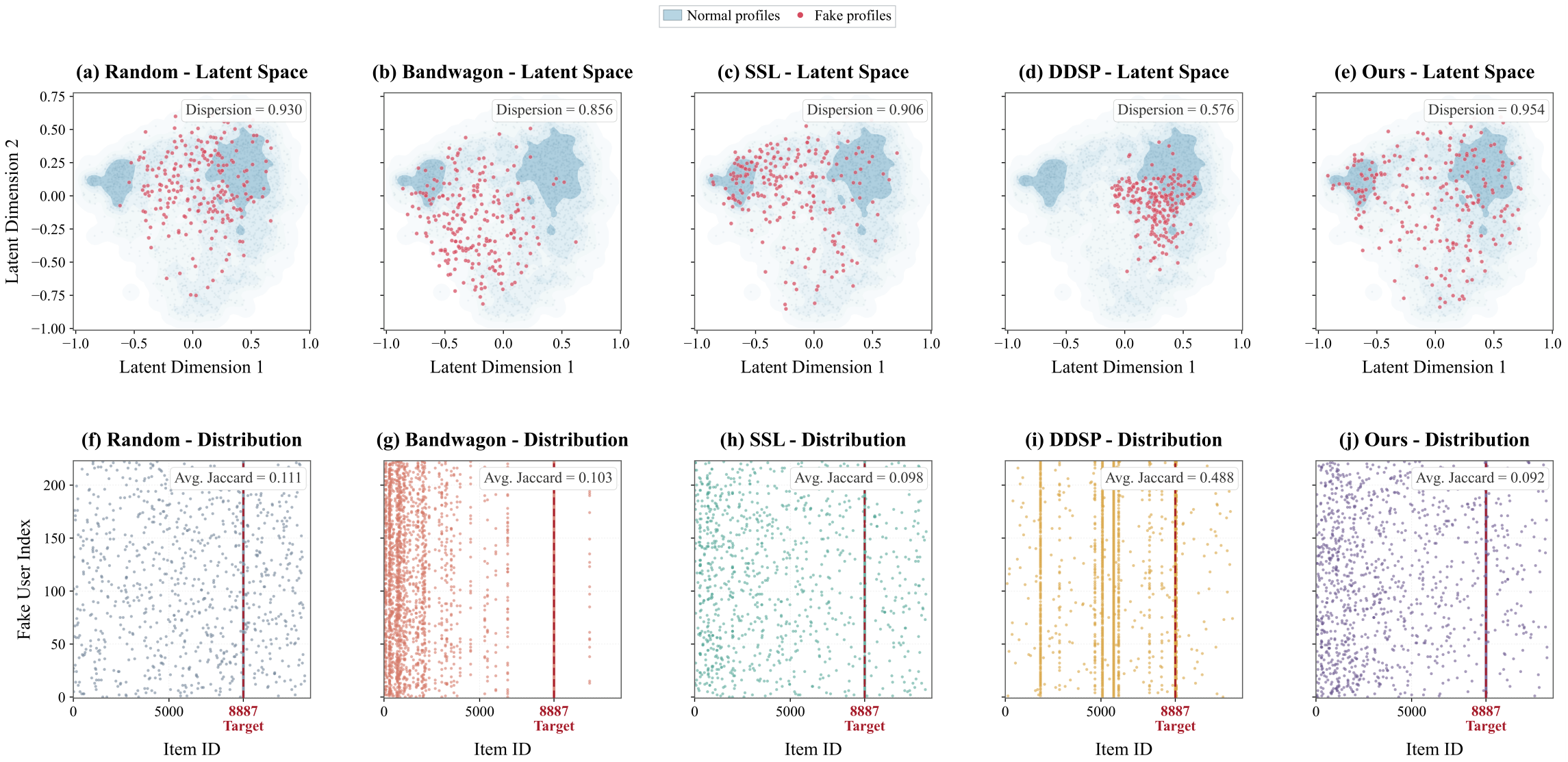}
    \caption{Comparison of latent-space and sequence distributions of generated poisoning profiles. (a)--(e) show the latent-space distributions of normal and fake profiles generated by Random Attack, Bandwagon Attack, SSL Attack, DDSP, and CoRePo, respectively. Dispersion denotes the average distance between fake-profile embeddings and their centroid. (f)--(j) show the corresponding item-level sequence distributions of fake profiles. Avg. Jaccard denotes the average pairwise Jaccard similarity between item sets of fake profiles.}
    \label{fig:latent_sequence_distribution}
\end{figure*}

We evaluate detection performance using the true-positive rate (TPR) and the area under the receiver operating characteristic curve (AUC). TPR measures the proportion of poisoning profiles correctly identified as anomalous, whereas AUC reflects the overall discriminative ability of the detector across different thresholds. Therefore, a lower TPR and an AUC closer to the random-guessing level of 0.5 indicate stronger embedding-space imperceptibility.

As reported in Table~\ref{tab:embedding_detection}, \textbf{CoRePo} consistently achieves the lowest TPR across all three detectors, with values of 10.76\%, 10.04\%, and 13.18\% under K-Means, kNN, and OC-SVM, respectively. These results are substantially lower than those of the competing attacks, indicating that the poisoning profiles generated by \textbf{CoRePo} are less likely to be detected as anomalous in the embedding space. In terms of AUC, \textbf{CoRePo} achieves the best results under K-Means and OC-SVM, and remains competitive under kNN, where its AUC of 0.62 is only slightly higher than the best result of 0.61 obtained by \textit{SSL Attack}. By contrast, \textit{Bandwagon Attack} and \textit{DDSP} exhibit markedly higher TPR and AUC values, suggesting that their injected profiles form more distinguishable abnormal patterns.

To further explain the detection results, we visualize the latent distribution and sequence distribution of generated profiles in Fig.~\ref{fig:latent_sequence_distribution}. In the latent-space plots, Dispersion denotes the average distance between fake-profile embeddings and their centroid, reflecting how widely the fake profiles are distributed. In the sequence-distribution plots, Avg. Jaccard denotes the average pairwise Jaccard similarity between item sets of fake profiles, reflecting inter-sequence homogenization. A higher Dispersion indicates a more scattered embedding distribution, while a lower Avg. Jaccard indicates stronger diversity among generated sequences.

From the visualization results, \textit{Random Attack} produces relatively scattered fake profiles. This is mainly because it selects items randomly, which can improve imperceptibility to some extent but fails to form effective promotion signals for the target item, leading to weak attack performance. \textit{Bandwagon Attack} mainly relies on popular items to construct fake sequences, causing the target item to repeatedly co-occur with a small set of high-frequency items. As a result, it shows clear clustering in the sequence distribution. \textit{SSL Attack} improves profile generation through a GAN-based framework, but due to the instability of GAN training, its generated samples still exhibit local clustering in the latent space. Although \textit{DDSP} introduces sequence diversity constraints, it pays insufficient attention to diversity across different generated profiles. Therefore, it not only shows clustering in the latent space but also forms several band-like structures in the sequence distribution, indicating that it repeatedly selects some high-scoring items as components of fake sequences and exhibits clear inter-sequence homogenization. In contrast, \textbf{CoRePo} produces profiles that lie closer to the genuine-user region in the latent space, while achieving high Dispersion and the lowest Avg. Jaccard. These results indicate greater representation-level consistency with genuine users and lower cross-profile homogeneity. This pattern is consistent with the roles of its two modules. First, PCTGO reduces candidate-space distortion and unnecessary disturbance to the learned preference structure. Second, CCR penalizes items repeatedly selected across retained fake profiles and incorporates representation distance into candidate reranking, thereby improving inter-sequence diversity and enriching local transition patterns. Overall, \textbf{CoRePo} improves embedding-space stealthiness while maintaining effective target promotion.

\section{Conclusion}
In this paper, we investigate targeted poisoning attacks against sequential recommender systems under limited interaction observability. We identify two limitations of existing surrogate-based autoregressive attacks: target-oriented objectives can distort candidate-score distributions and learned preference structures during surrogate training, while insufficient inter-sequence diversity control produces repetitive poisoning profiles and restricts target-related evidence to narrow preference contexts. To address these issues, we propose \textbf{CoRePo}, which integrates Preference-Constrained Target Generation Optimization (PCTGO) and Controlled Candidate Refinement (CCR). PCTGO jointly optimizes the recommendation objective and a band-constrained attack objective, regulating the target score within a plausible high-ranking region to provide sufficient exposure while reducing unnecessary preference disturbance. CCR combines inter-sequence frequency penalization, sequence representation-distance reranking, and target-aware validity filtering to reduce profile homogenization and diversify target-related transitions. Experiments on three real-world datasets show that \textbf{CoRePo} consistently outperforms existing baselines while causing limited degradation in recommendation utility. With complete interaction sequences from only \(10\%\) of users observable, it improves target-item HR@10 by \(48.81\%\) on average over the strongest baseline. Additional defense, latent-space, and detection analyses further demonstrate its effectiveness and stealthiness.

\begin{acks}
Qi Xuan is supported in part by the Yangtze River Delta Science and Technology Innovation Community Joint Research Project under Grants 2025CSJGG01000 and 2026ZY03003. Shanqing Yu is supported in part by the Key Research and Development Program of Zhejiang Province under Grant 2024C01025 and by the Zhejiang Provincial Natural Science Foundation of China under Grant ZCLY24F0302.
\end{acks}
\bibliographystyle{ACM-Reference-Format}
\bibliography{references}










\end{document}